\documentclass[longauth]{aa}

\usepackage{graphicx}
\usepackage{natbib}
\usepackage{comment}
\defcitealias{EP-Pezzotta}{P24}
\usepackage{scalerel}

\usepackage[table]{xcolor}

\usepackage{txfonts}

\usepackage[pdfencoding=auto,psdextra]{hyperref}
\hypersetup{
    colorlinks=true,
    linkcolor=blue,
    filecolor=magenta,      
    urlcolor=blue,
    citecolor=blue
}
\makeatletter
\renewcommand*\aa@pageof{, page \thepage{} of \pageref*{LastPage}}
\makeatother

\usepackage[utf8]{inputenc}

\usepackage[switch, modulo]{lineno}
\linenumbers

\usepackage{euclid}
\usepackage{multirow}

\usepackage{csquotes}
\usepackage[capitalise]{cleveref}
\Crefname{section}{Sect.}{Sects.}

\newcommand{\Ms}{\, h^{-1} \, M_\odot}
\newcommand{\Mpc}{\, h^{-1} \, {\rm Mpc}}
\newcommand{\cGpc}{\, h^{-3} \, {\rm Gpc}^3}

\newcommand{\rlp}{r_{\, {\rm LP}} }
\newcommand{\slp}{s_{\, {\rm LP}} }

\begin{document}

\title{\Euclid: The Linear Point standard ruler on the \Euclid Flagship simulation\thanks{This paper is published on behalf of the Euclid Consortium.}}

\newcommand{\orcid}[1]{} 
\author{F.~Oppizzi\orcid{0000-0003-3904-8370}\thanks{\email{filippo.oppizzi@unipd.it}}\inst{\ref{aff1}}
\and S.~Anselmi\orcid{0000-0002-3579-9583}\inst{\ref{aff2},\ref{aff3},\ref{aff4}}
\and A.~Renzi\orcid{0000-0001-9856-1970}\inst{\ref{aff3},\ref{aff2}}
\and G.~Starkman\orcid{0000-0002-5053-1542}\inst{\ref{aff5}}
\and P.-S.~Corasaniti\orcid{0000-0002-6386-7846}\inst{\ref{aff6},\ref{aff7}}
\and A.~G.~S\'anchez\orcid{0000-0003-1198-831X}\inst{\ref{aff8}}
\and M.~Ballardini\orcid{0000-0003-4481-3559}\inst{\ref{aff9},\ref{aff10},\ref{aff11}}
\and A.~Begnoni\orcid{0000-0003-4603-6992}\inst{\ref{aff12},\ref{aff2}}
\and J.~Bel\inst{\ref{aff13}}
\and L.~Blot\orcid{0000-0002-9622-7167}\inst{\ref{aff14},\ref{aff6}}
\and M.-A.~Breton\inst{\ref{aff15}}
\and T.~Brinckmann\orcid{0000-0002-1492-5181}\inst{\ref{aff9},\ref{aff10}}
\and S.~Casas\orcid{0000-0002-4751-5138}\inst{\ref{aff16}}
\and S.~Davini\orcid{0000-0003-3269-1718}\inst{\ref{aff1}}
\and S.~Dusini\orcid{0000-0002-1128-0664}\inst{\ref{aff2}}
\and A.~G.~Ferrari\orcid{0009-0005-5266-4110}\inst{\ref{aff17}}
\and M.~Lattanzi\orcid{0000-0003-1059-2532}\inst{\ref{aff10}}
\and M.~Lembo\orcid{0000-0002-5271-5070}\inst{\ref{aff7},\ref{aff9},\ref{aff10}}
\and N.~Mauri\orcid{0000-0001-8196-1548}\inst{\ref{aff18},\ref{aff17}}
\and L.~Pagano\orcid{0000-0003-1820-5998}\inst{\ref{aff9},\ref{aff10}}
\and G.~Parimbelli\orcid{0000-0002-2539-2472}\inst{\ref{aff19},\ref{aff20},\ref{aff21}}
\and F.~Passalacqua\orcid{0000-0002-8606-4093}\inst{\ref{aff3},\ref{aff2}}
\and Y.~Rasera\orcid{0000-0003-3424-6941}\inst{\ref{aff22},\ref{aff6},\ref{aff23}}
\and C.~Sirignano\orcid{0000-0002-0995-7146}\inst{\ref{aff3},\ref{aff2}}
\and G.~Sirri\orcid{0000-0003-2626-2853}\inst{\ref{aff17}}
\and L.~Stanco\orcid{0000-0002-9706-5104}\inst{\ref{aff2}}
\and G.~Testera\inst{\ref{aff1}}
\and R.~Teyssier\orcid{0000-0001-7689-0933}\inst{\ref{aff24}}
\and S.~Tosi\orcid{0000-0002-7275-9193}\inst{\ref{aff25},\ref{aff1},\ref{aff26}}
\and A.~Troja\orcid{0000-0003-0239-4595}\inst{\ref{aff3},\ref{aff2}}
\and M.~Viel\orcid{0000-0002-2642-5707}\inst{\ref{aff27},\ref{aff28},\ref{aff21},\ref{aff29},\ref{aff30}}
\and B.~Altieri\orcid{0000-0003-3936-0284}\inst{\ref{aff31}}
\and S.~Andreon\orcid{0000-0002-2041-8784}\inst{\ref{aff26}}
\and N.~Auricchio\orcid{0000-0003-4444-8651}\inst{\ref{aff11}}
\and C.~Baccigalupi\orcid{0000-0002-8211-1630}\inst{\ref{aff27},\ref{aff28},\ref{aff29},\ref{aff21}}
\and M.~Baldi\orcid{0000-0003-4145-1943}\inst{\ref{aff32},\ref{aff11},\ref{aff17}}
\and A.~Balestra\orcid{0000-0002-6967-261X}\inst{\ref{aff33}}
\and P.~Battaglia\orcid{0000-0002-7337-5909}\inst{\ref{aff11}}
\and A.~Biviano\orcid{0000-0002-0857-0732}\inst{\ref{aff28},\ref{aff27}}
\and M.~Brescia\orcid{0000-0001-9506-5680}\inst{\ref{aff34},\ref{aff35}}
\and J.~Brinchmann\orcid{0000-0003-4359-8797}\inst{\ref{aff36},\ref{aff37},\ref{aff38}}
\and S.~Camera\orcid{0000-0003-3399-3574}\inst{\ref{aff39},\ref{aff40},\ref{aff41}}
\and G.~Ca\~nas-Herrera\orcid{0000-0003-2796-2149}\inst{\ref{aff42},\ref{aff43}}
\and V.~Capobianco\orcid{0000-0002-3309-7692}\inst{\ref{aff41}}
\and V.~F.~Cardone\inst{\ref{aff44},\ref{aff45}}
\and J.~Carretero\orcid{0000-0002-3130-0204}\inst{\ref{aff46},\ref{aff47}}
\and M.~Castellano\orcid{0000-0001-9875-8263}\inst{\ref{aff44}}
\and G.~Castignani\orcid{0000-0001-6831-0687}\inst{\ref{aff11}}
\and S.~Cavuoti\orcid{0000-0002-3787-4196}\inst{\ref{aff35},\ref{aff48}}
\and K.~C.~Chambers\orcid{0000-0001-6965-7789}\inst{\ref{aff49}}
\and A.~Cimatti\inst{\ref{aff18}}
\and C.~Colodro-Conde\inst{\ref{aff50}}
\and G.~Congedo\orcid{0000-0003-2508-0046}\inst{\ref{aff51}}
\and L.~Conversi\orcid{0000-0002-6710-8476}\inst{\ref{aff52},\ref{aff31}}
\and Y.~Copin\orcid{0000-0002-5317-7518}\inst{\ref{aff53}}
\and F.~Courbin\orcid{0000-0003-0758-6510}\inst{\ref{aff54},\ref{aff55}}
\and H.~M.~Courtois\orcid{0000-0003-0509-1776}\inst{\ref{aff56}}
\and A.~Da~Silva\orcid{0000-0002-6385-1609}\inst{\ref{aff57},\ref{aff58}}
\and H.~Degaudenzi\orcid{0000-0002-5887-6799}\inst{\ref{aff59}}
\and G.~De~Lucia\orcid{0000-0002-6220-9104}\inst{\ref{aff28}}
\and H.~Dole\orcid{0000-0002-9767-3839}\inst{\ref{aff60}}
\and F.~Dubath\orcid{0000-0002-6533-2810}\inst{\ref{aff59}}
\and C.~A.~J.~Duncan\orcid{0009-0003-3573-0791}\inst{\ref{aff51}}
\and X.~Dupac\inst{\ref{aff31}}
\and S.~Escoffier\orcid{0000-0002-2847-7498}\inst{\ref{aff61}}
\and M.~Farina\orcid{0000-0002-3089-7846}\inst{\ref{aff62}}
\and R.~Farinelli\inst{\ref{aff11}}
\and S.~Ferriol\inst{\ref{aff53}}
\and F.~Finelli\orcid{0000-0002-6694-3269}\inst{\ref{aff11},\ref{aff63}}
\and P.~Fosalba\orcid{0000-0002-1510-5214}\inst{\ref{aff64},\ref{aff19}}
\and S.~Fotopoulou\orcid{0000-0002-9686-254X}\inst{\ref{aff65}}
\and N.~Fourmanoit\orcid{0009-0005-6816-6925}\inst{\ref{aff61}}
\and M.~Frailis\orcid{0000-0002-7400-2135}\inst{\ref{aff28}}
\and E.~Franceschi\orcid{0000-0002-0585-6591}\inst{\ref{aff11}}
\and M.~Fumana\orcid{0000-0001-6787-5950}\inst{\ref{aff66}}
\and S.~Galeotta\orcid{0000-0002-3748-5115}\inst{\ref{aff28}}
\and K.~George\orcid{0000-0002-1734-8455}\inst{\ref{aff67}}
\and B.~Gillis\orcid{0000-0002-4478-1270}\inst{\ref{aff51}}
\and C.~Giocoli\orcid{0000-0002-9590-7961}\inst{\ref{aff11},\ref{aff17}}
\and J.~Gracia-Carpio\inst{\ref{aff8}}
\and A.~Grazian\orcid{0000-0002-5688-0663}\inst{\ref{aff33}}
\and F.~Grupp\inst{\ref{aff8},\ref{aff68}}
\and S.~V.~H.~Haugan\orcid{0000-0001-9648-7260}\inst{\ref{aff69}}
\and W.~Holmes\inst{\ref{aff70}}
\and F.~Hormuth\inst{\ref{aff71}}
\and A.~Hornstrup\orcid{0000-0002-3363-0936}\inst{\ref{aff72},\ref{aff73}}
\and K.~Jahnke\orcid{0000-0003-3804-2137}\inst{\ref{aff74}}
\and M.~Jhabvala\inst{\ref{aff75}}
\and E.~Keih\"anen\orcid{0000-0003-1804-7715}\inst{\ref{aff76}}
\and S.~Kermiche\orcid{0000-0002-0302-5735}\inst{\ref{aff61}}
\and A.~Kiessling\orcid{0000-0002-2590-1273}\inst{\ref{aff70}}
\and M.~Kilbinger\orcid{0000-0001-9513-7138}\inst{\ref{aff15}}
\and B.~Kubik\orcid{0009-0006-5823-4880}\inst{\ref{aff53}}
\and H.~Kurki-Suonio\orcid{0000-0002-4618-3063}\inst{\ref{aff77},\ref{aff78}}
\and O.~Lahav\orcid{0000-0002-1134-9035}\inst{\ref{aff79}}
\and A.~M.~C.~Le~Brun\orcid{0000-0002-0936-4594}\inst{\ref{aff6}}
\and S.~Ligori\orcid{0000-0003-4172-4606}\inst{\ref{aff41}}
\and P.~B.~Lilje\orcid{0000-0003-4324-7794}\inst{\ref{aff69}}
\and V.~Lindholm\orcid{0000-0003-2317-5471}\inst{\ref{aff77},\ref{aff78}}
\and I.~Lloro\orcid{0000-0001-5966-1434}\inst{\ref{aff80}}
\and G.~Mainetti\orcid{0000-0003-2384-2377}\inst{\ref{aff81}}
\and D.~Maino\inst{\ref{aff82},\ref{aff66},\ref{aff83}}
\and E.~Maiorano\orcid{0000-0003-2593-4355}\inst{\ref{aff11}}
\and O.~Mansutti\orcid{0000-0001-5758-4658}\inst{\ref{aff28}}
\and S.~Marcin\inst{\ref{aff84}}
\and O.~Marggraf\orcid{0000-0001-7242-3852}\inst{\ref{aff85}}
\and M.~Martinelli\orcid{0000-0002-6943-7732}\inst{\ref{aff44},\ref{aff45}}
\and N.~Martinet\orcid{0000-0003-2786-7790}\inst{\ref{aff86}}
\and F.~Marulli\orcid{0000-0002-8850-0303}\inst{\ref{aff87},\ref{aff11},\ref{aff17}}
\and R.~J.~Massey\orcid{0000-0002-6085-3780}\inst{\ref{aff88}}
\and E.~Medinaceli\orcid{0000-0002-4040-7783}\inst{\ref{aff11}}
\and S.~Mei\orcid{0000-0002-2849-559X}\inst{\ref{aff89},\ref{aff90}}
\and M.~Melchior\inst{\ref{aff91}}
\and Y.~Mellier\thanks{Deceased}\inst{\ref{aff92},\ref{aff7}}
\and M.~Meneghetti\orcid{0000-0003-1225-7084}\inst{\ref{aff11},\ref{aff17}}
\and E.~Merlin\orcid{0000-0001-6870-8900}\inst{\ref{aff44}}
\and G.~Meylan\inst{\ref{aff93}}
\and A.~Mora\orcid{0000-0002-1922-8529}\inst{\ref{aff94}}
\and M.~Moresco\orcid{0000-0002-7616-7136}\inst{\ref{aff87},\ref{aff11}}
\and L.~Moscardini\orcid{0000-0002-3473-6716}\inst{\ref{aff87},\ref{aff11},\ref{aff17}}
\and R.~Nakajima\orcid{0009-0009-1213-7040}\inst{\ref{aff85}}
\and C.~Neissner\orcid{0000-0001-8524-4968}\inst{\ref{aff95},\ref{aff47}}
\and S.-M.~Niemi\orcid{0009-0005-0247-0086}\inst{\ref{aff42}}
\and C.~Padilla\orcid{0000-0001-7951-0166}\inst{\ref{aff95}}
\and S.~Paltani\orcid{0000-0002-8108-9179}\inst{\ref{aff59}}
\and F.~Pasian\orcid{0000-0002-4869-3227}\inst{\ref{aff28}}
\and K.~Pedersen\inst{\ref{aff96}}
\and V.~Pettorino\orcid{0000-0002-4203-9320}\inst{\ref{aff42}}
\and A.~Pezzotta\orcid{0000-0003-0726-2268}\inst{\ref{aff26}}
\and S.~Pires\orcid{0000-0002-0249-2104}\inst{\ref{aff15}}
\and G.~Polenta\orcid{0000-0003-4067-9196}\inst{\ref{aff97}}
\and M.~Poncet\inst{\ref{aff98}}
\and L.~A.~Popa\inst{\ref{aff99}}
\and L.~Pozzetti\orcid{0000-0001-7085-0412}\inst{\ref{aff11}}
\and F.~Raison\orcid{0000-0002-7819-6918}\inst{\ref{aff8}}
\and J.~Rhodes\orcid{0000-0002-4485-8549}\inst{\ref{aff70}}
\and G.~Riccio\inst{\ref{aff35}}
\and E.~Romelli\orcid{0000-0003-3069-9222}\inst{\ref{aff28}}
\and M.~Roncarelli\orcid{0000-0001-9587-7822}\inst{\ref{aff11}}
\and R.~Saglia\orcid{0000-0003-0378-7032}\inst{\ref{aff68},\ref{aff8}}
\and Z.~Sakr\orcid{0000-0002-4823-3757}\inst{\ref{aff100},\ref{aff101},\ref{aff102}}
\and D.~Sapone\orcid{0000-0001-7089-4503}\inst{\ref{aff103}}
\and B.~Sartoris\orcid{0000-0003-1337-5269}\inst{\ref{aff68},\ref{aff28}}
\and M.~Schirmer\orcid{0000-0003-2568-9994}\inst{\ref{aff74}}
\and P.~Schneider\orcid{0000-0001-8561-2679}\inst{\ref{aff85}}
\and T.~Schrabback\orcid{0000-0002-6987-7834}\inst{\ref{aff104}}
\and A.~Secroun\orcid{0000-0003-0505-3710}\inst{\ref{aff61}}
\and G.~Seidel\orcid{0000-0003-2907-353X}\inst{\ref{aff74}}
\and S.~Serrano\orcid{0000-0002-0211-2861}\inst{\ref{aff64},\ref{aff105},\ref{aff19}}
\and P.~Simon\inst{\ref{aff85}}
\and J.~Steinwagner\orcid{0000-0001-7443-1047}\inst{\ref{aff8}}
\and P.~Tallada-Cresp\'{i}\orcid{0000-0002-1336-8328}\inst{\ref{aff46},\ref{aff47}}
\and A.~N.~Taylor\inst{\ref{aff51}}
\and I.~Tereno\orcid{0000-0002-4537-6218}\inst{\ref{aff57},\ref{aff106}}
\and N.~Tessore\orcid{0000-0002-9696-7931}\inst{\ref{aff79}}
\and S.~Toft\orcid{0000-0003-3631-7176}\inst{\ref{aff107},\ref{aff108}}
\and R.~Toledo-Moreo\orcid{0000-0002-2997-4859}\inst{\ref{aff109}}
\and F.~Torradeflot\orcid{0000-0003-1160-1517}\inst{\ref{aff47},\ref{aff46}}
\and A.~Tsyganov\inst{\ref{aff110}}
\and I.~Tutusaus\orcid{0000-0002-3199-0399}\inst{\ref{aff19},\ref{aff64},\ref{aff101}}
\and L.~Valenziano\orcid{0000-0002-1170-0104}\inst{\ref{aff11},\ref{aff63}}
\and J.~Valiviita\orcid{0000-0001-6225-3693}\inst{\ref{aff77},\ref{aff78}}
\and T.~Vassallo\orcid{0000-0001-6512-6358}\inst{\ref{aff28}}
\and G.~Verdoes~Kleijn\orcid{0000-0001-5803-2580}\inst{\ref{aff111}}
\and A.~Veropalumbo\orcid{0000-0003-2387-1194}\inst{\ref{aff26},\ref{aff1},\ref{aff25}}
\and Y.~Wang\orcid{0000-0002-4749-2984}\inst{\ref{aff112}}
\and J.~Weller\orcid{0000-0002-8282-2010}\inst{\ref{aff68},\ref{aff8}}
\and G.~Zamorani\orcid{0000-0002-2318-301X}\inst{\ref{aff11}}
\and M.~Maturi\orcid{0000-0002-3517-2422}\inst{\ref{aff100},\ref{aff113}}}
										   
\institute{INFN-Sezione di Genova, Via Dodecaneso 33, 16146, Genova, Italy\label{aff1}
\and
INFN-Padova, Via Marzolo 8, 35131 Padova, Italy\label{aff2}
\and
Dipartimento di Fisica e Astronomia "G. Galilei", Universit\`a di Padova, Via Marzolo 8, 35131 Padova, Italy\label{aff3}
\and
Laboratoire Univers et Th\'eorie, Observatoire de Paris, Universit\'e PSL, Universit\'e Paris Cit\'e, CNRS, 92190 Meudon, France\label{aff4}
\and
CERCA/ISO, Department of Physics, Case Western Reserve University, 10900 Euclid Avenue, Cleveland, OH 44106, USA\label{aff5}
\and
Laboratoire d'etude de l'Univers et des phenomenes eXtremes, Observatoire de Paris, Universit\'e PSL, Sorbonne Universit\'e, CNRS, 92190 Meudon, France\label{aff6}
\and
Institut d'Astrophysique de Paris, UMR 7095, CNRS, and Sorbonne Universit\'e, 98 bis boulevard Arago, 75014 Paris, France\label{aff7}
\and
Max Planck Institute for Extraterrestrial Physics, Giessenbachstr. 1, 85748 Garching, Germany\label{aff8}
\and
Dipartimento di Fisica e Scienze della Terra, Universit\`a degli Studi di Ferrara, Via Giuseppe Saragat 1, 44122 Ferrara, Italy\label{aff9}
\and
Istituto Nazionale di Fisica Nucleare, Sezione di Ferrara, Via Giuseppe Saragat 1, 44122 Ferrara, Italy\label{aff10}
\and
INAF-Osservatorio di Astrofisica e Scienza dello Spazio di Bologna, Via Piero Gobetti 93/3, 40129 Bologna, Italy\label{aff11}
\and
Dipartimento di Fisica e Astronomia ``G. Galilei", Universit\`a di Padova, Vicolo dell'Osservatorio 3, 35122 Padova, Italy\label{aff12}
\and
Aix-Marseille Universit\'e, Universit\'e de Toulon, CNRS, CPT, Marseille, France\label{aff13}
\and
Center for Data-Driven Discovery, Kavli IPMU (WPI), UTIAS, The University of Tokyo, Kashiwa, Chiba 277-8583, Japan\label{aff14}
\and
Universit\'e Paris-Saclay, Universit\'e Paris Cit\'e, CEA, CNRS, AIM, 91191, Gif-sur-Yvette, France\label{aff15}
\and
Institute for Theoretical Particle Physics and Cosmology (TTK), RWTH Aachen University, 52056 Aachen, Germany\label{aff16}
\and
INFN-Sezione di Bologna, Viale Berti Pichat 6/2, 40127 Bologna, Italy\label{aff17}
\and
Dipartimento di Fisica e Astronomia "Augusto Righi" - Alma Mater Studiorum Universit\`a di Bologna, Viale Berti Pichat 6/2, 40127 Bologna, Italy\label{aff18}
\and
Institute of Space Sciences (ICE, CSIC), Campus UAB, Carrer de Can Magrans, s/n, 08193 Barcelona, Spain\label{aff19}
\and
Dipartimento di Fisica, Universit\`a degli studi di Genova, and INFN-Sezione di Genova, via Dodecaneso 33, 16146, Genova, Italy\label{aff20}
\and
SISSA, International School for Advanced Studies, Via Bonomea 265, 34136 Trieste TS, Italy\label{aff21}
\and
Institut universitaire de France (IUF), 1 rue Descartes, 75231 PARIS CEDEX 05, France\label{aff22}
\and
Universit\'e Paris-Cit\'e, 5 Rue Thomas Mann, 75013, Paris, France\label{aff23}
\and
Department of Astrophysical Sciences, Peyton Hall, Princeton University, Princeton, NJ 08544, USA\label{aff24}
\and
Dipartimento di Fisica, Universit\`a di Genova, Via Dodecaneso 33, 16146, Genova, Italy\label{aff25}
\and
INAF-Osservatorio Astronomico di Brera, Via Brera 28, 20122 Milano, Italy\label{aff26}
\and
IFPU, Institute for Fundamental Physics of the Universe, via Beirut 2, 34151 Trieste, Italy\label{aff27}
\and
INAF-Osservatorio Astronomico di Trieste, Via G. B. Tiepolo 11, 34143 Trieste, Italy\label{aff28}
\and
INFN, Sezione di Trieste, Via Valerio 2, 34127 Trieste TS, Italy\label{aff29}
\and
ICSC - Centro Nazionale di Ricerca in High Performance Computing, Big Data e Quantum Computing, Via Magnanelli 2, Bologna, Italy\label{aff30}
\and
ESAC/ESA, Camino Bajo del Castillo, s/n., Urb. Villafranca del Castillo, 28692 Villanueva de la Ca\~nada, Madrid, Spain\label{aff31}
\and
Dipartimento di Fisica e Astronomia, Universit\`a di Bologna, Via Gobetti 93/2, 40129 Bologna, Italy\label{aff32}
\and
INAF-Osservatorio Astronomico di Padova, Via dell'Osservatorio 5, 35122 Padova, Italy\label{aff33}
\and
Department of Physics "E. Pancini", University Federico II, Via Cinthia 6, 80126, Napoli, Italy\label{aff34}
\and
INAF-Osservatorio Astronomico di Capodimonte, Via Moiariello 16, 80131 Napoli, Italy\label{aff35}
\and
Instituto de Astrof\'isica e Ci\^encias do Espa\c{c}o, Universidade do Porto, CAUP, Rua das Estrelas, PT4150-762 Porto, Portugal\label{aff36}
\and
Faculdade de Ci\^encias da Universidade do Porto, Rua do Campo de Alegre, 4150-007 Porto, Portugal\label{aff37}
\and
European Southern Observatory, Karl-Schwarzschild-Str.~2, 85748 Garching, Germany\label{aff38}
\and
Dipartimento di Fisica, Universit\`a degli Studi di Torino, Via P. Giuria 1, 10125 Torino, Italy\label{aff39}
\and
INFN-Sezione di Torino, Via P. Giuria 1, 10125 Torino, Italy\label{aff40}
\and
INAF-Osservatorio Astrofisico di Torino, Via Osservatorio 20, 10025 Pino Torinese (TO), Italy\label{aff41}
\and
European Space Agency/ESTEC, Keplerlaan 1, 2201 AZ Noordwijk, The Netherlands\label{aff42}
\and
Leiden Observatory, Leiden University, Einsteinweg 55, 2333 CC Leiden, The Netherlands\label{aff43}
\and
INAF-Osservatorio Astronomico di Roma, Via Frascati 33, 00078 Monteporzio Catone, Italy\label{aff44}
\and
INFN-Sezione di Roma, Piazzale Aldo Moro, 2 - c/o Dipartimento di Fisica, Edificio G. Marconi, 00185 Roma, Italy\label{aff45}
\and
Centro de Investigaciones Energ\'eticas, Medioambientales y Tecnol\'ogicas (CIEMAT), Avenida Complutense 40, 28040 Madrid, Spain\label{aff46}
\and
Port d'Informaci\'{o} Cient\'{i}fica, Campus UAB, C. Albareda s/n, 08193 Bellaterra (Barcelona), Spain\label{aff47}
\and
INFN -- Sezione di Napoli, Via Cinthia 6, 80126, Napoli, Italy\label{aff48}
\and
Institute for Astronomy, University of Hawaii, 2680 Woodlawn Drive, Honolulu, HI 96822, USA\label{aff49}
\and
Instituto de Astrof\'{\i}sica de Canarias, E-38205 La Laguna, Tenerife, Spain\label{aff50}
\and
Institute for Astronomy, University of Edinburgh, Royal Observatory, Blackford Hill, Edinburgh EH9 3HJ, UK\label{aff51}
\and
European Space Agency/ESRIN, Largo Galileo Galilei 1, 00044 Frascati, Roma, Italy\label{aff52}
\and
Universit\'e Lyon 1, CNRS/IN2P3, IP2I Lyon, Villeurbanne, France\label{aff53}
\and
Institut de Ci\`{e}ncies del Cosmos (ICCUB), Universitat de Barcelona (IEEC-UB), Mart\'{i} i Franqu\`{e}s 1, 08028 Barcelona, Spain\label{aff54}
\and
Instituci\'o Catalana de Recerca i Estudis Avan\c{c}ats (ICREA), Passeig de Llu\'{\i}s Companys 23, 08010 Barcelona, Spain\label{aff55}
\and
Universit\'e Lyon 1, CNRS/IN2P3, IUF, IP2I Lyon, Villeurbanne, France \label{aff56}
\and
Departamento de F\'isica, Faculdade de Ci\^encias, Universidade de Lisboa, Edif\'icio C8, Campo Grande, PT1749-016 Lisboa, Portugal\label{aff57}
\and
Instituto de Astrof\'isica e Ci\^encias do Espa\c{c}o, Faculdade de Ci\^encias, Universidade de Lisboa, Campo Grande, 1749-016 Lisboa, Portugal\label{aff58}
\and
Department of Astronomy, University of Geneva, ch. d'Ecogia 16, 1290 Versoix, Switzerland\label{aff59}
\and
Universit\'e Paris-Saclay, CNRS, Institut d'astrophysique spatiale, 91405, Orsay, France\label{aff60}
\and
Aix-Marseille Universit\'e, CNRS/IN2P3, CPPM, Marseille, France\label{aff61}
\and
INAF-Istituto di Astrofisica e Planetologia Spaziali, via del Fosso del Cavaliere, 100, 00100 Roma, Italy\label{aff62}
\and
INFN-Bologna, Via Irnerio 46, 40126 Bologna, Italy\label{aff63}
\and
Institut d'Estudis Espacials de Catalunya (IEEC),  Edifici RDIT, Campus UPC, 08860 Castelldefels, Barcelona, Spain\label{aff64}
\and
School of Physics, HH Wills Physics Laboratory, University of Bristol, Tyndall Avenue, Bristol, BS8 1TL, UK\label{aff65}
\and
INAF-IASF Milano, Via Alfonso Corti 12, 20133 Milano, Italy\label{aff66}
\and
University Observatory, LMU Faculty of Physics, Scheinerstr.~1, 81679 Munich, Germany\label{aff67}
\and
Universit\"ats-Sternwarte M\"unchen, Fakult\"at f\"ur Physik, Ludwig-Maximilians-Universit\"at M\"unchen, Scheinerstr.~1, 81679 M\"unchen, Germany\label{aff68}
\and
Institute of Theoretical Astrophysics, University of Oslo, P.O. Box 1029 Blindern, 0315 Oslo, Norway\label{aff69}
\and
Jet Propulsion Laboratory, California Institute of Technology, 4800 Oak Grove Drive, Pasadena, CA, 91109, USA\label{aff70}
\and
Felix Hormuth Engineering, Goethestr. 17, 69181 Leimen, Germany\label{aff71}
\and
Technical University of Denmark, Elektrovej 327, 2800 Kgs. Lyngby, Denmark\label{aff72}
\and
Cosmic Dawn Center (DAWN), Denmark\label{aff73}
\and
Max-Planck-Institut f\"ur Astronomie, K\"onigstuhl 17, 69117 Heidelberg, Germany\label{aff74}
\and
NASA Goddard Space Flight Center, Greenbelt, MD 20771, USA\label{aff75}
\and
Department of Physics and Helsinki Institute of Physics, Gustaf H\"allstr\"omin katu 2, University of Helsinki, 00014 Helsinki, Finland\label{aff76}
\and
Department of Physics, P.O. Box 64, University of Helsinki, 00014 Helsinki, Finland\label{aff77}
\and
Helsinki Institute of Physics, Gustaf H{\"a}llstr{\"o}min katu 2, University of Helsinki, 00014 Helsinki, Finland\label{aff78}
\and
Department of Physics and Astronomy, University College London, Gower Street, London WC1E 6BT, UK\label{aff79}
\and
SKAO, Jodrell Bank, Lower Withington, Macclesfield SK11 9FT, UK\label{aff80}
\and
Centre de Calcul de l'IN2P3/CNRS, 21 avenue Pierre de Coubertin 69627 Villeurbanne Cedex, France\label{aff81}
\and
Dipartimento di Fisica "Aldo Pontremoli", Universit\`a degli Studi di Milano, Via Celoria 16, 20133 Milano, Italy\label{aff82}
\and
INFN-Sezione di Milano, Via Celoria 16, 20133 Milano, Italy\label{aff83}
\and
University of Applied Sciences and Arts of Northwestern Switzerland, School of Computer Science, 5210 Windisch, Switzerland\label{aff84}
\and
Universit\"at Bonn, Argelander-Institut f\"ur Astronomie, Auf dem H\"ugel 71, 53121 Bonn, Germany\label{aff85}
\and
Aix-Marseille Universit\'e, CNRS, CNES, LAM, Marseille, France\label{aff86}
\and
Dipartimento di Fisica e Astronomia "Augusto Righi" - Alma Mater Studiorum Universit\`a di Bologna, via Piero Gobetti 93/2, 40129 Bologna, Italy\label{aff87}
\and
Department of Physics, Institute for Computational Cosmology, Durham University, South Road, Durham, DH1 3LE, UK\label{aff88}
\and
Universit\'e Paris Cit\'e, CNRS, Astroparticule et Cosmologie, 75013 Paris, France\label{aff89}
\and
CNRS-UCB International Research Laboratory, Centre Pierre Bin\'etruy, IRL2007, CPB-IN2P3, Berkeley, USA\label{aff90}
\and
University of Applied Sciences and Arts of Northwestern Switzerland, School of Engineering, 5210 Windisch, Switzerland\label{aff91}
\and
Institut d'Astrophysique de Paris, 98bis Boulevard Arago, 75014, Paris, France\label{aff92}
\and
Institute of Physics, Laboratory of Astrophysics, Ecole Polytechnique F\'ed\'erale de Lausanne (EPFL), Observatoire de Sauverny, 1290 Versoix, Switzerland\label{aff93}
\and
Telespazio UK S.L. for European Space Agency (ESA), Camino bajo del Castillo, s/n, Urbanizacion Villafranca del Castillo, Villanueva de la Ca\~nada, 28692 Madrid, Spain\label{aff94}
\and
Institut de F\'{i}sica d'Altes Energies (IFAE), The Barcelona Institute of Science and Technology, Campus UAB, 08193 Bellaterra (Barcelona), Spain\label{aff95}
\and
DARK, Niels Bohr Institute, University of Copenhagen, Jagtvej 155, 2200 Copenhagen, Denmark\label{aff96}
\and
Space Science Data Center, Italian Space Agency, via del Politecnico snc, 00133 Roma, Italy\label{aff97}
\and
Centre National d'Etudes Spatiales -- Centre spatial de Toulouse, 18 avenue Edouard Belin, 31401 Toulouse Cedex 9, France\label{aff98}
\and
Institute of Space Science, Str. Atomistilor, nr. 409 M\u{a}gurele, Ilfov, 077125, Romania\label{aff99}
\and
Institut f\"ur Theoretische Physik, University of Heidelberg, Philosophenweg 16, 69120 Heidelberg, Germany\label{aff100}
\and
Institut de Recherche en Astrophysique et Plan\'etologie (IRAP), Universit\'e de Toulouse, CNRS, UPS, CNES, 14 Av. Edouard Belin, 31400 Toulouse, France\label{aff101}
\and
Universit\'e St Joseph; Faculty of Sciences, Beirut, Lebanon\label{aff102}
\and
Departamento de F\'isica, FCFM, Universidad de Chile, Blanco Encalada 2008, Santiago, Chile\label{aff103}
\and
Universit\"at Innsbruck, Institut f\"ur Astro- und Teilchenphysik, Technikerstr. 25/8, 6020 Innsbruck, Austria\label{aff104}
\and
Satlantis, University Science Park, Sede Bld 48940, Leioa-Bilbao, Spain\label{aff105}
\and
Instituto de Astrof\'isica e Ci\^encias do Espa\c{c}o, Faculdade de Ci\^encias, Universidade de Lisboa, Tapada da Ajuda, 1349-018 Lisboa, Portugal\label{aff106}
\and
Cosmic Dawn Center (DAWN)\label{aff107}
\and
Niels Bohr Institute, University of Copenhagen, Jagtvej 128, 2200 Copenhagen, Denmark\label{aff108}
\and
Universidad Polit\'ecnica de Cartagena, Departamento de Electr\'onica y Tecnolog\'ia de Computadoras,  Plaza del Hospital 1, 30202 Cartagena, Spain\label{aff109}
\and
Centre for Information Technology, University of Groningen, P.O. Box 11044, 9700 CA Groningen, The Netherlands\label{aff110}
\and
Kapteyn Astronomical Institute, University of Groningen, PO Box 800, 9700 AV Groningen, The Netherlands\label{aff111}
\and
Infrared Processing and Analysis Center, California Institute of Technology, Pasadena, CA 91125, USA\label{aff112}
\and
Zentrum f\"ur Astronomie, Universit\"at Heidelberg, Philosophenweg 12, 69120 Heidelberg, Germany\label{aff113}}     

\abstract{
The imprint of the baryon acoustic oscillations on the two-point clustering correlation function (2PCF) results in a distinct feature, the mid-point between the peak and dip at ${\sim}\,100\Mpc$, dubbed the Linear Point (LP), which has been shown to provide a geometric standard ruler that is only weakly altered by late-time nonlinear effects.
Given its data-driven definition, the LP can be used to estimate cosmic distances without relying on the modelling of the impact of late-time nonlinearities on the 2PCF.
The accuracy of the LP's weak dependence on late-time nonlinear effects needs to be determined in the specific context of the \emph{Euclid} mission.
This is investigated by employing the Flagship simulation I snapshots at redshifts compatible with the \emph{Euclid} spectroscopic surveys ($0.9 \le z \le 1.8$). 
We assess the LP accuracy for both the halo and galaxy distributions. 
Galaxies are placed in halos by means of a halo occupation distribution (HOD) prescription constrained to reproduce the foreseen spectroscopic clustering of the H$\alpha$ galaxies.
In this analysis, we investigate the effect of nonlinearities present in real space and those induced by the nonlinear map between real and redshift space (i.e., the space where the 2PCF will be estimated from the observed data). 
To determine the LP position, we employ a model-independent LP estimator with a polynomial basis. 
The very large volume spanned by the Flagship I simulation snapshots allows us to test the accuracy with a very high precision, entirely satisfactory for the future \emph{Euclid} data analysis.
We confirm that the LP accuracy is compatible with its exploitation as a cosmological standard ruler with the forthcoming \Euclid data.
Along the way we provide results on the LP's dependence on the covariance matrix, strengthening the argument for the model-independence of the LP.
Finally, given the \emph{Euclid} specifications, we forecast that the LP will allow us to estimate cosmic distances at percent-level precision.
    }


   \titlerunning{The Linear Point standard ruler on the \Euclid Flagship simulation}
   \authorrunning{Oppizzi et al.}
   
   \maketitle
\nolinenumbers
   
\section{\label{sc:Intro}Introduction}

One of the landmarks guiding our understanding of physical cosmology is the large-scale structure (LSS), defined as the large-scale distributions of galaxies, as observed by galaxy surveys (e.g., see \citealp{1980lssu.book.....P}). 
Galaxy clustering observables, i.e., statistical characterizations of how galaxies cluster under the effect of large-scale gravity, are considered a goldmine of cosmological information.
For this reason, several spectroscopic galaxy surveys have been carried out. 
An incomplete list includes 2dFGRS \citep{2001MNRAS.328.1039C}, 6dfGS \citep{2009MNRAS.399..683J}, VVDS \citep{,2013A&A...559A..14L}, WiggleZ \citep{2010MNRAS.401.1429D}, VIPERS \citep{2014A&A...566A.108G}, SDSS with BOSS and eBOSS \citep{2000AJ....120.1579Y, 2013AJ....145...10D,2016AJ....151...44D}.

Over the next ten years, ongoing and future spectroscopic galaxy surveys will extend our map of the LSS. 
They will provide galaxy catalogues by observing both from the ground (e.g., DESI, see \citealp{2016arXiv161100036D}; 4MOST, e.g. \citealp{2019Msngr.175...50R}, and PFS, see \citealp{2014PASJ...66R...1T}) and from space (e.g., \emph{Euclid}, see \citealp{EuclidSkyOverview}, and Roman satellites \citealp{2022ApJ...928....1W}).
Covering large sky areas and a large range of redshifts, they will both increase the statistical sample of galaxies and investigate nearly unexplored redshift ranges.
In particular, the \emph{Euclid} mission will
make high-quality space-based observations (i.e., with no atmospheric blurring).
\emph{Euclid} is equipped with two main science instruments: the Near Infrared Spectrometer and Photometer (NISP; \citealp{EuclidSkyNISP}) and the visible imaging instrument (VIS; \citealp{EuclidSkyVIS}).
These were designed to deliver precise and accurate cosmological data both for weak lensing and galaxy clustering.

Traditionally, galaxy-clustering investigations exploited the galaxy two-point correlation function (2PCF), see e.g. \cite{1980lssu.book.....P}. 
This is defined through the excess of clustering compared to a purely random distribution.
The 2PCF has some interesting and convenient properties: 
it is one of the simplest tools we can use in this context, 
it has a high signal-to-noise, and it is closely related to the statistical properties of the Universe's initial conditions\footnote{If, in accordance with the standard cosmological model, the statistical properties of the initial conditions are close to Gaussian \citep{2020A&A...641A...9P}.}.

Starting forty years ago, the assumed simple connection of the 2PCF to the inflationary primordial power spectrum has been questioned. 
Kaiser first understood that galaxies do not randomly populate the underlying matter field \citep{1984ApJ...284L...9K}, an effect  dubbed `galaxy bias'.
A few years later, Kaiser also found that galaxies' peculiar velocities are a source of anisotropy for the 2PCF, the so-called redshift-space distortions (RSD), see \cite{1987MNRAS.227....1K}. 
At the time, both effects were modelled in linear perturbation theory. 

The real conundrum arrived after the discovery of late-time cosmic acceleration \citep{1999ApJ...517..565P,1998AJ....116.1009R} and the cosmological constraints reported by the Cosmic Microwave Background (CMB) missions COBE and WMAP \citep{1996ApJ...473..576F,2003ApJS..148..175S}.
These established $\Lambda$CDM as the standard cosmological model and, at the same time, sharpened our knowledge of the cosmological parameters. 
This set a more stable theoretical ground to investigate the effects of nonlinearities on late-time observables, such as the galaxy 2PCF.
Therefore, starting in the late 2000s, more and more scientists started to investigate quantitatively the effects of nonlinearities, such as nonlinear gravitational evolution, 
the nonlinear map between real and redshift space, and the nonlinear relation between the matter field and the halo or galaxy distributions (e.g., \citealp{2008PhRvD..77d3525S,2006PhRvD..73f3519C,2004PhRvD..70h3007S}).
It is now well-established in the LSS cosmological community that, in order to properly compare observations with theoretical predictions, late-time nonlinearities cannot be neglected. 
And, the more numerous the galaxies we discover, the more accurate the predictions that are needed \citep{2009MNRAS.400..851S} in order to match the statistical power of the data.
All galaxy clustering probes, that aim to constrain cosmological parameters, must face the challenge of modelling nonlinear effects. 
This is the case for the approaches performing full fits to the galaxy clustering observables (see e.g.~\citealp{2009MNRAS.400.1643S,2017MNRAS.464.1640S,2016MNRAS.458.4462B,EP-Pezzotta})
or the ones using their specific features such as the RSD (see e.g.~\citealp{2004PhRvD..69d4005L,2008Natur.451..541G,2013MNRAS.430..924C}), or the imprint on the galaxy distribution of acoustic waves propagating in the primordial baryon-photon plasma, the so-called baryon acoustic oscillations (BAO),  see e.g.~\cite{2010deot.book..246B,2005ApJ...633..560E,2008MNRAS.390.1470S,2014MNRAS.441...24A,2016MNRAS.457.1770C}.
In the latter case, a variety of methods have been developed to estimate cosmological distance information from BAO measurements (see e.g.~\citealp{2008ApJ...686...13S, 2012MNRAS.427.2146X, 2024MNRAS.534..544C, 2025PhRvD.112h3515A, EP-Sarpa}), often in combination with model reconstruction techniques having the intent of improving the signal-to-noise ratio (see e.g.~\citealp{2007ApJ...664..675E, 2019MNRAS.484.3818S, 2024MNRAS.534..544C, 2025PhRvD.112h3515A, EP-Sarpa}).
 
 In order to evade the non-trivial challenges of modelling nonlinearities, a complementary approach was developed over the last few years, 
 which focus on a specific feature of the 2PCF that was found to be very weakly sensitive to the late-time nonlinearities.
 This feature was dubbed the `Linear Point' (LP), and it was understood that it can serve as a cosmological standard ruler \citep{2016MNRAS.455.2474A,2018PhRvL.121b1302A,2018PhRvD..98b3527A,2020PhRvD.101h3517O,2023MNRAS.525.1746H,2022MNRAS.517.4696P,2024arXiv240704692L}.
The LP is defined  simply as the midpoint position between the peak and dip of the 2PCF at BAO scales.
Given its simple data-driven definition, the LP can be estimated from data through a cosmological model-independent approach \citep{2018PhRvL.121b1302A,2018PhRvD..98b3527A}.
Furthermore, given that the LP is insensitive to the 2PCF amplitude and is nearly unaffected by nonlinearities, its theoretical prediction is simply obtained employing the linear approximation.
Since the LP is also independent of the primordial-fluctuation parameters, it can be employed  naturally to estimate cosmic distances by exploiting the Alcock--Paczynski distortions \citep{2016MNRAS.455.2474A,2020PhRvD.101h3517O}. 
This idea was successfully applied to the CMASS and LOWZ galaxy samples (as defined by the BOSS collaboration) for which cosmic distances were inferred \citep{2018PhRvL.121b1302A}. 
Notice finally that, because it avoids some conventional assumptions, the LP approach results in approximately $10$--$40\%$ lower precision than the standard analyses \citep{2018PhRvL.121b1302A}.

To be more specific, taking advantage of the above mentioned LP properties and the Alcock--Paczynski equation for the monopole 2PCF, we can estimate a quantity conventionally called `cosmic distance' \cite{2018PhRvL.121b1302A}.
It is given by $s_{\rm LP}/D_V(z)$, where $s_{\rm LP}$ is the redshift independent LP comoving length and 
\begin{equation}
	D_{V}(z) \equiv \left[(1+z)^{2}D^2_{A}(z)\frac{cz}{H(z)}\right]^{{1/3}}\,. 
	\label{xi:y}
\end{equation}
Here $H(z)$ is the Hubble rate and $D_A(z)$ is the angular-diameter distance.

The stability of the LP with respect to the effect of late-time nonlinearities is supported by analytical arguments and validated by several $N$-body simulation analyses (e.g., \citealp{2016MNRAS.455.2474A,2021JCAP...01..009P,2021PhRvD.104d3530N}). 
These studies have tested the validity of the LP as a cosmological standard ruler for different cosmological model assumptions including the effect of spatial curvature  \citep{2019PhRvD..99l3515A, 2023PhRvD.107l3506A}, Dark Energy (DE) models \citep{2019PhRvD..99l3515A}, neutrino mass \citep{2021JCAP...01..009P} and, more recently, in the context of modified gravity scenarios \citep{2024arXiv240609379L}. However, such analyses were not specific to any galaxy survey. Here, we aim to perform an in-depth analysis of the measurement of the LP  expected from the \Euclid survey. To this purpose we use the synthetic catalogue of galaxies from the Flagship simulation \citep{EuclidSkyFlagship}.

We devote this paper specifically to testing the LP with the expected \emph{Euclid} catalogues of objects. 
We focus here on the \emph{Euclid} Flagship 1 (FS1) simulation snapshots \citep{EuclidSkyFlagship}. 
In future analyses, more observational realism will be considered, such as the survey geometry and the purity of the observed sample \citep{EuclidSkyOverview}.
A further reason to employ the FS1 snapshots is that they probe a very large volume. 
In this way we can test, with the expected \Euclid objects, the LP behaviour with a precision and accuracy much higher than that expected from \emph{Euclid}.
This will give us a greater degree of control (or understanding) of our theoretical systematics.

Below, we first validate the LP-estimation pipeline with the FS1 halo snapshot catalogues. 
We then show results for the expected \emph{Euclid} galaxies in real and redshift space. 
We also present and discuss results on the dependence of the LP estimation on the covariance matrix. 
This analysis further reinforces the model-independence of the LP.
Finally, we present a forecast of the expected statistical errors of the cosmic distances we will measure by exploiting the LP standard ruler.
This is based  on the \emph{Euclid} specifications as presented in \cite{Blanchard-EP7}.    

The manuscript is structured as follow. In \cref{sc:data} we explain the methodology employed: we introduce the \emph{Euclid} Flagship simulation; we explain how we estimate the 2PCF covariance;  we present the methodology to estimate the  LP and show how to validate it. In \cref{sc:res} we present our results and discuss their dependence on the precise knowledge of the 2PCF covariance matrix; we forecast the expected LP cosmic-distance errors given the \emph{Euclid} specifications. In \cref{sec:conc} we conclude. In the appendix we report the precise numbers we obtained from the FS1 LP estimate.

\section{\label{sc:data} Methodology}
In this section we present the procedure employed to estimate the LP position from sets of simulated halos and galaxies.
Our goal is to investigate, for the first time, the LP's behaviour for the kind of galaxies that \Euclid expects to observe, as modeled by the \emph{Euclid} FS1 simulation.
We start by briefly summarizing the features of the FS1 simulation.
We then describe the halo and galaxy 2PCF estimates that we perform and the approximation employed to estimate the 2PCF covariance matrix. 
Finally, we explain the methodology used to estimate the LP position and its error.

\subsection{\label{ssc:sim} \Euclid Simulations}

Our halo and galaxy catalogues are extracted from the redshift snapshots of the FS1.
FS1 is one of the largest cosmological $N$-body simulations ever made. 
It simulates a volume of $54\cGpc$ (side $3780\Mpc$) containing two trillion dark matter particles of $2.4 \times 10^9\Ms$ each.
FS1 was obtained by running the PKDGRAV3 code \citep{Potter2017} on the Piz Daint supercomputer at the Swiss National Supercomputing Centre. 
The large simulation volume and high resolution are motivated by the large volume that \Euclid will survey and the relatively low masses of halos where H$\alpha$ galaxies (the main \Euclid target) are supposed to live.

The Flagship simulation assumes a flat $\Lambda$CDM cosmological model. The nominal cosmological parameters are the reduced Hubble parameter $h=0.67$, the cold dark matter density parameter $\omega_{\rm c}=0.121$, the baryon density parameter $\omega_{\rm b}=0.0220$, the total neutrino mass $M_\nu = 0 \, {\rm eV}$,  the linear power spectrum amplitude on the scale of $8\Mpc$, $\sigma_8=0.83$, and the scalar spectral index $n_{\rm s}=0.96$. 

In their analysis of the power spectrum of FS1,
\cite{EP-Pezzotta} (P24 hereafter) noticed a discrepancy between the best-fit values of the parameters and the nominal cosmology.
After a thoughtful further analysis, they concluded that changing the value of the scalar index to $n_{\rm s}=0.97$ while keeping the other parameters fixed solved the tension.
In accordance with the team that runs the simulation, they adopted this solution to set the fiducial cosmology. 
We follow this choice.
In this respect however, it is worth mentioning that the LP is almost insensitive to the value of the scalar spectral index,
therefore, the impact of this discrepancy on our analysis will be marginal. 
\begin{table}[tbp!]
\caption{Specifications of the halo samples selected from the \emph{Euclid} FS1. For each redshift (first column) and mass cut (second column), the table lists the total number of halos $N_{\rm h}$, the comoving number density $n_{\rm h}$, and the linear bias factor $b$. The latter derives from the real-space 2PCF in the scale range $30\textrm{--}80\Mpc$.}
\smallskip
\label{table:samhal}
\smallskip
\begin{tabular}{ccccc}
\hline\hline
 & & & & \\[-9pt]
$z$ & $M_{\rm cut} \ [h^{-1} \, M_\odot]$ & $N_{\rm h}$ & $ n_{\rm h} \ [h^3 \, {\rm Mpc^{-3}}]$ & $b$ \\
 & & & & \\[-9pt]
\hline 
 & & & & \\[-9pt]
\multirow{4}{*}{$0.9$}
& $10^{11.07} $            & \num{868096787}           & \SI{1.6e-02}{} & 1.04\\
& $10^{12}\phantom{00}$    & \num{211364215}           & \SI{3.9e-03}{} & 1.42 \\
& $10^{13}\phantom{00}$    & \phantom{0}\num{15665863} & \SI{2.9e-04}{} & 2.41\\
& $10^{13.5}\phantom{0}$   & \phantom{00}\num{2985582} & \SI{5.5e-05}{} & 3.38 \\
\hline
 & & & & \\[-9pt]
\multirow{4}{*}{$1.2$}
& $10^{11.07}$           & \num{ 854873932} &\SI{1.6e-02}{} & 1.17\\
& $10^{12}\phantom{00}$  &  \num{ 193089569 } &\SI{3.6e-03}{} & 1.66 \\
& $10^{13}\phantom{00}$  &  \phantom{0}\num{ 11777053 } &\SI{2.2e-04}{} & 2.90\\
& $10^{13.5}\phantom{0}$ &  \phantom{00}\num{ 1844173 } &\SI{3.4e-05}{} & 4.15 \\
\hline 
 & & & & \\[-9pt]
\multirow{4}{*}{$1.5$}
& $10^{11.07}$           &  \num{819749070} &\SI{1.5e-02}{} & 1.35\\
& $10^{12}\phantom{00}$  &  \num{166253307} &\SI{3.1e-03}{} & 2.00 \\
& $10^{13}\phantom{00}$  &  \phantom{00}\num{7730852} &\SI{1.4e-04}{} & 3.58\\
& $10^{13.5}\phantom{0}$ &  \phantom{000}\num{922317} &\SI{1.7e-05}{} & 5.19 \\
\hline 
 & & & & \\[-9pt]
\multirow{4}{*}{$1.8$}
& $10^{11.07}$           &  \num{779236097} &\SI{1.4e-02}{}   & 1.51\\
& $10^{12}\phantom{00}$  &  \num{143998075} &\SI{2.7e-03}{} & 2.28 \\
& $10^{13}\phantom{00}$  &  \phantom{00}\num{5314820} &\SI{9.8e-05}{} & 4.16\\
& $10^{13.5}\phantom{0}$ &  \phantom{000}\num{502095} &\SI{9.3e-06}{} & 6.08 \\
\hline
\end{tabular}
\end{table}

One of the main advantages of the LP \citep{2016MNRAS.455.2474A,2018PhRvD..98b3527A} is that its position is weakly sensitive to late-time nonlinearities, the mass of target halos, and the kind of galaxies being considered.
With the \Euclid Flagship simulation we can investigate the LP position for both halos and galaxies and compare it with its value predicted by linear theory.
Consistent with the redshifts of galaxies that \Euclid will survey, we consider simulation snapshots corresponding to four different redshifts: $z=0.9, 1.2, 1.5, 1.8$.

In order to select sets of halos of different masses, we built halo samples with masses above a cutoff $M_{\rm cut}$ (in practice each sample is dominated by the lower mass limit, i.e., halos with masses ${\sim}\, M_{\rm cut}$). 
We consider four mass cutoffs, namely $10^{11.07}$, $\,10^{12}$, $\,10^{13}$, $\, 10^{13.5} \Ms$, yielding a number of dark matter particles per halo from a few tens to more than tens of thousands.
The smallest mass cutoff guarantees to faithfully resolve all halos and includes a significant fraction of the H$\alpha$-galaxy hosts targeted by \emph{Euclid} (\citetalias{EP-Pezzotta}, \citealp{EuclidSkyFlagship}).
Since we need to estimate the 2PCF from the halo samples and the pair-counting algorithms are very time-consuming, we diluted the samples with the lowest $M_{\rm cut}$ by randomly selecting \SI{50}{\%} of halos. 
This operation does not bias the LP estimation, it only increases the size of its estimated statistical error.  This is harmless given the goals of the present manuscript.
The other samples did not require such dilution.
The higher mass halos also host H$\alpha$ galaxies even if they are more and more subdominant. We verified that, for $M_{\rm cut}=10^{14}\Ms$, the number of simulated halos is too small to perform an LP analysis. Anyhow, halos more massive than $10^{14}\Ms$ should be highly subdominant for the \emph{Euclid} galaxy-clustering probes.

The specifications of the halo catalogues we considered are listed in \cref{table:samhal}. 
As we discuss the linear matter-halo bias in \cref{ssc:meas}, we add its values in the fifth column of \cref{table:samhal} for completeness.
\begin{table}[tbp!]
\caption{The same as \cref{table:samhal}, but for the galaxy samples, divided by redshift (first column) and HOD model (second column).}
\smallskip
\label{table:samgal}
\smallskip
\begin{tabular}{ccccc}
\hline\hline
 & & & & \\[-9pt]
$z$ & HOD & $N_{\rm g}$ & $ n_{\rm g} \ [h^3 \ {\rm Mpc^{-3}}]$ & $b$ \\
 & & & & \\[-9pt]
\hline 
 & & & & \\[-9pt]
\multirow{2}{*}{$0.9$}
& 1 & \num{201816513} & \SI{3.7e-03}{} & 1.36\\
& 3 & \num{110321755} & \SI{2.0e-03}{} & 1.41 \\
\hline
 & & & & \\[-9pt]
\multirow{2}{*}{$1.2$}
& 1 & \num{108057141} & \SI{2.0e-03}{} & 1.67\\
& 3 & \phantom{0}\num{55563490} & \SI{1.0e-03}{} & 1.77 \\
\hline 
 & & & & \\[-9pt]
\multirow{2}{*}{$1.5$}
& 1 & \phantom{0}\num{69132138} & \SI{1.3e-03}{} & 1.99\\
& 3 & \phantom{0}\num{31613213} & \SI{5.9e-04}{} & 2.04 \\
\hline 
 & & & & \\[-9pt]
\multirow{2}{*}{$1.8$}
& 1 & \phantom{0}\num{24553758} & \SI{4.5e-04}{} & 2.49\\
& 3 & \phantom{0}\num{16926864} & \SI{3.1e-04}{} & 2.53 \\
\hline
\end{tabular}
\end{table}
\begin{figure}[tbp!]
\centering
\includegraphics[angle=0,width=1.0\hsize]{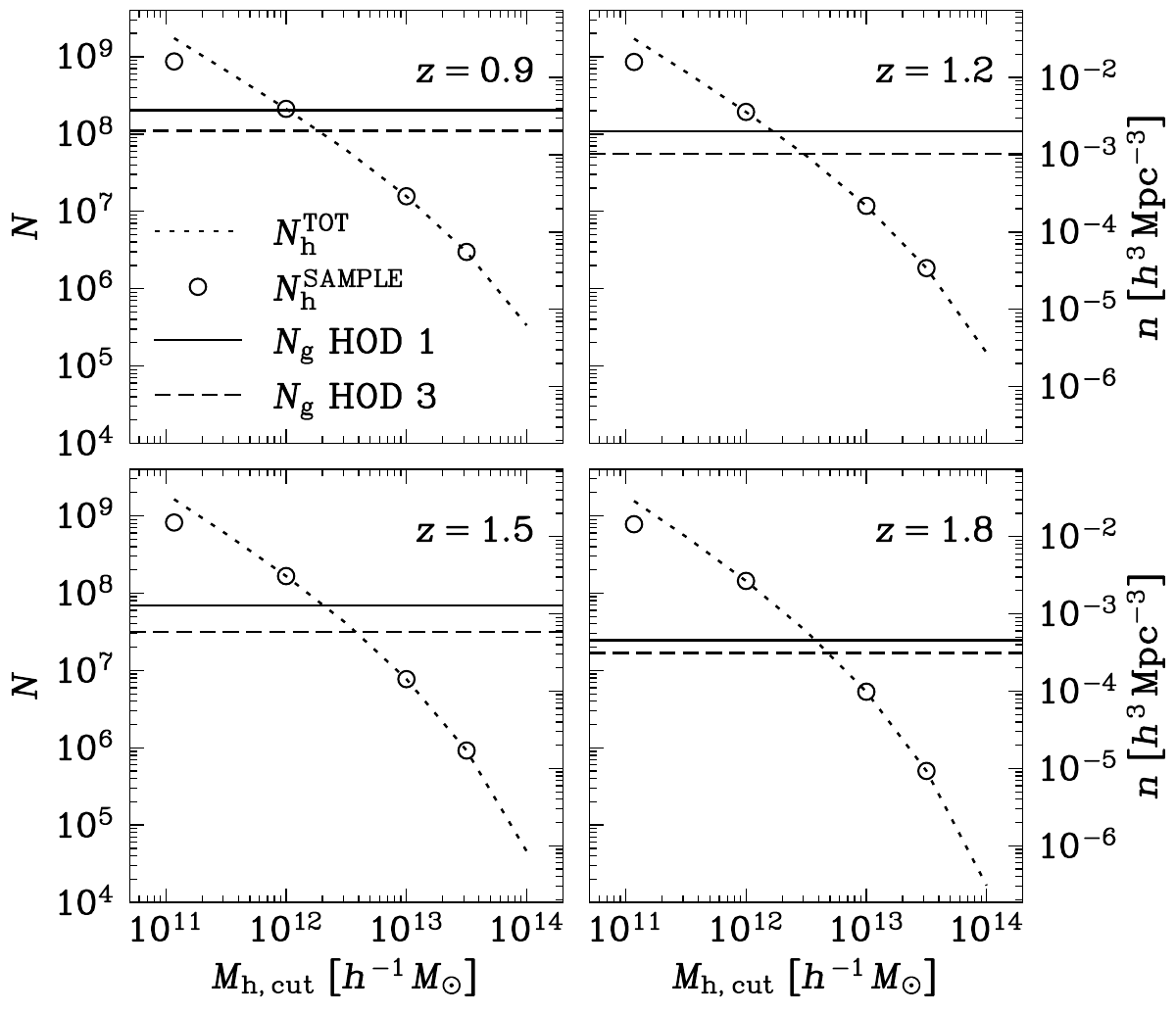}
\caption{Total number (left axes) and comoving number density (right axes) of halos in the four FS1 redshift snapshots (dotted lines) and in the samples used in the analysis (circles) as a function of the mass cut. The horizontal lines mark the galaxy number and number density in the HOD model 1 (black line) and 3 (dashed line) samples.}
\label{fig:number}
\end{figure}

To investigate the LP stability with galaxies, we exploit galaxy catalogues built specifically to emulate the expected \emph{Euclid} target sources.
The production of the galaxy sample used in this work is described in \citetalias{EP-Pezzotta}. 
Here, we summarise the procedure and the properties of the samples.
A galaxy population matching the abundance and clustering of the FS1 lightcone catalogues was inserted into the halo snapshots.
Two halo occupation distribution (HOD) models were adopted, resulting in two distinct data sets with different number densities of H$\alpha$ emitters.
By construction, each HOD reproduces the luminosity function detailed in \cite{2016A&A...590A...3P}, referred to as models 1 and 3. 
We refer to the corresponding catalogues as HOD 1 and HOD 3, respectively.
The main difference between the two catalogues is the number of objects, with HOD 1 counting twice as many galaxies as HOD 3.
As highlighted in \citetalias{EP-Pezzotta}, observational effects such as purity, incompleteness, and selection function were not considered in the production of these samples.
As a consequence, the galaxy number density is higher than the one expected in the real survey at the corresponding redshift (see, e.g., Table 3 of \citealt{Blanchard-EP7}).
We summarise the specifications of these samples in \cref{table:samgal}.

In real observations, the Doppler effect, caused by galaxy peculiar velocities along the line of sight, distorts the cosmological redshifts. 
These RSD are the most relevant source of anisotropy in the 2PCF \citep{1987MNRAS.227....1K}.
The RSD corrections to the real space 2PCF comes with a relevant nonlinear contribution at scales of ${\sim}\, 100 \Mpc$ \citep{2002PhR...367....1B,2004PhRvD..70h3007S}.
We work in the framework of the plane-parallel approximation, where this effect can be accurately reproduced by distorting the comoving position of particles along the direction chosen to be the line of sight (LoS). 
We refer to these catalogues as redshift-space catalogues.

The LP position was found to be weakly sensitive to the corrections given by RSD \citep{2016MNRAS.455.2474A}.
This is re-assessed for the FS1 halos and galaxies. We thus estimate the LP shift both in real space and in redshift space. 
In redshift space, we compute the RSD and perform the LP analysis, taking as line-of-sight direction successively each of the three coordinates;
the three resulting sets are designated $x$, $y$, and $z$ in the following.

In \cref{fig:number}, we plot the number of objects and the comoving number densities, $n$, in each sample used in this work and in the FS1 halo catalogues as a function of the mass cut-off.
We recall that, due to dilution, the halo samples with the lowest $M_{\rm cut}$ count half of the objects compared to the total number of FS1 halos in the same mass range.
\begin{figure}[tbp!]
\centering
\includegraphics[angle=0,width=1.0\hsize]{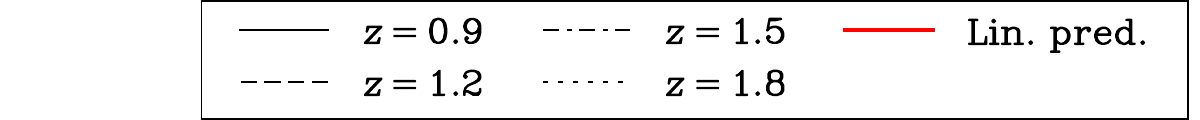}
\includegraphics[angle=0,width=1.0\hsize]{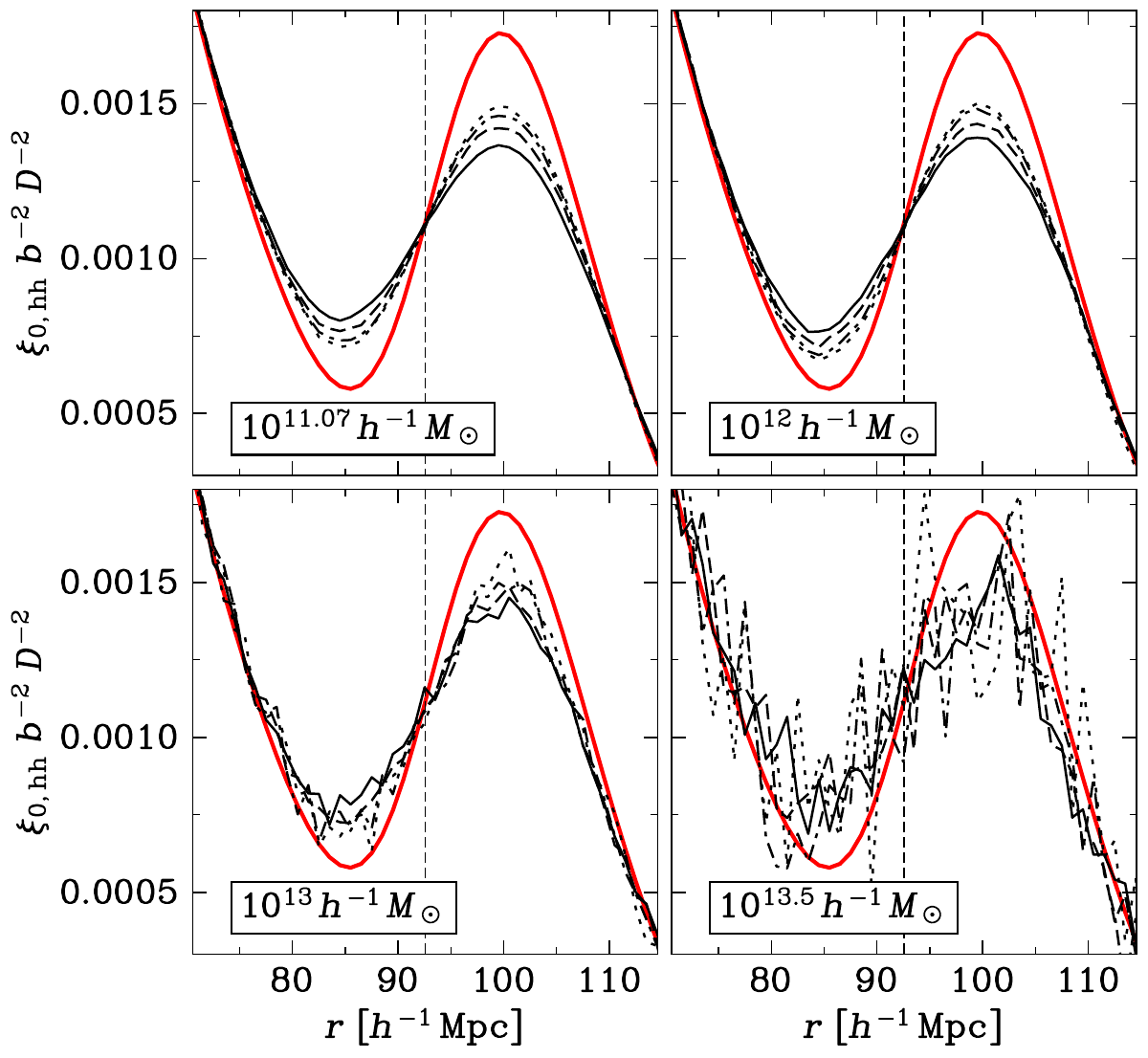}
\caption{Halo 2PCF monopole $\xi_{0,\rm hh}$ in real space, rescaled by the linear bias $b$ and the growth factor $D$, compared with the prediction from linear theory at $z=0$ (red lines). Each panel refers to the samples with the specified mass cut. The black lines represent the different redshift snapshots as described in the legend. The dashed vertical lines mark the position of the LP in linear theory $r_{\rm LP}=92.57 \Mpc$.}
\label{fig:xihr}
\end{figure}
\subsection{\label{ssc:meas} Two-point correlation function from the Flagship simulation}
\begin{figure}[tbp!]
\centering
\includegraphics[angle=0,width=1.0\hsize]{Images/xi_rescaled_legend_larger.pdf}
\includegraphics[angle=0,width=1.0\hsize]{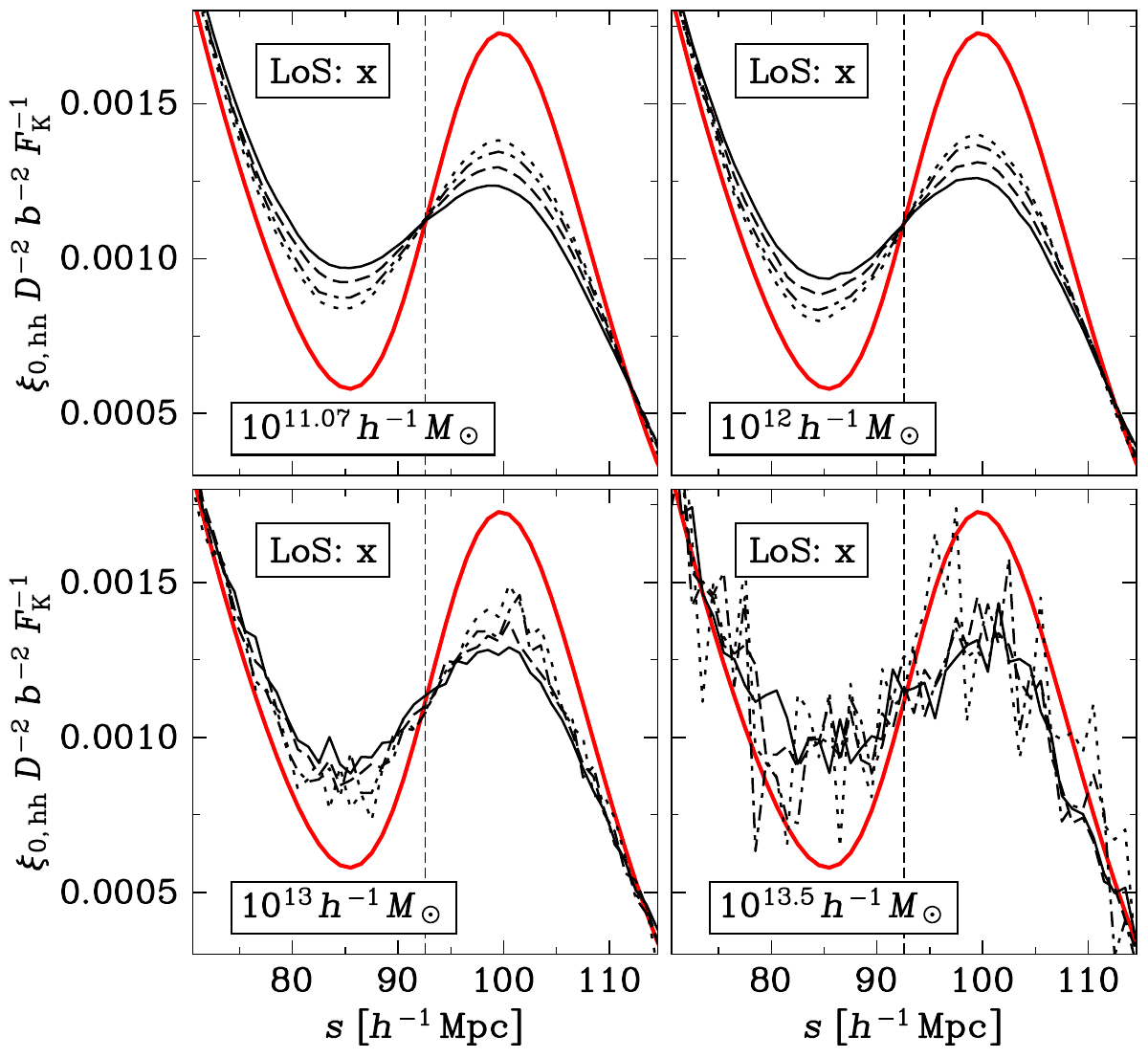}
\caption{Halo 2PCF monopole $\xi_{0,\rm hh}$ in redshift space, taking as LoS the $x$ (first) coordinate of the catalogues in the computation of RSD. All measurements are rescaled by the linear bias $b$, the Kaiser factor $F_{\rm K}$, and the growth factor $D$, compared to the prediction from linear theory at $z=0$ (red line). Each panel refers to the samples with the specified mass cut. The black lines represent the different redshift snapshots as described in the legend. The dashed vertical lines mark the position of the LP in linear theory equal to $92.57 \Mpc$.   }
\label{fig:xihzx}
\end{figure}

We estimate the 2PCF $\xi_{XX}$, where $X$ stands for the tracer of the matter field (i.e.~halos or galaxies), from the simulation snapshots using the pair-counting estimator \citep{1980lssu.book.....P}.
We take advantage of the \texttt{Corrfunc} public code \citep{2020MNRAS.491.3022S} to quickly count pairs.
The pair-counting algorithm consistently assumes periodic boundary conditions (see e.g.~\cite{EP-Guidi, 2012arXiv1210.1833A})\footnote{We verified the difference between the 2PCFs obtained with the \texttt{CUTE\_box} public code and  \texttt{Corrfunc} are within $0.3$\% of the statistical uncertainties.}
We set the pair-separation bin width to $1\Mpc$ and the range to $0\textrm{--}150\Mpc$. This allows us to accurately rebin to larger bin widths as needed.
In the following, as per standard convention, we use $r$ to denote the real space coordinates and $s$ for the redshift space ones.

As noted above, halos and galaxies are nonlinear tracers of the matter-density field. 
Within the linear approximation, the relation between the tracers and the matter field in real space is usually expressed in terms of the linear tracer-matter bias $b(z)$ \citep{1984ApJ...284L...9K},
\begin{equation}
    \xi_{XX}^\textrm{lin}(r)= b^2(z) \xi_{\rm m}^\textrm{lin}(r)\;,
\end{equation}
where $\xi_{\rm m}^\textrm{lin}$ is the linear prediction for the matter correlation function.
In redshift space, for the monopole correlation function we have instead \citep{1987MNRAS.227....1K}
\begin{equation}
    \xi_{0, XX}^\textrm{lin}(s)= b^2(z) F_{\rm K}(z)\, \xi_{\rm m}^\textrm{lin}(s)\;,
\end{equation}
where we defined 
\begin{equation}
    F_{\rm K}\coloneqq \left(\,1+\frac{2f(z)}{3b(z)}+\frac{f^2(z)}{5b^2(z)}\,\right)\;,
\end{equation}
$f= \mathrm{d} \ln D /  \, \mathrm{d} \ln a$ is the growth rate, and $D(z)$ is the growth factor. 
For conciseness, in the following we omit the redshift dependence of $D$, $f$, $b$, and $F_{\rm K}$.

\begin{figure}[tbp!]
\centering
\includegraphics[angle=0,width=1.0\hsize]{Images/xi_rescaled_legend_larger.pdf}
\includegraphics[angle=0,width=1.0\hsize]{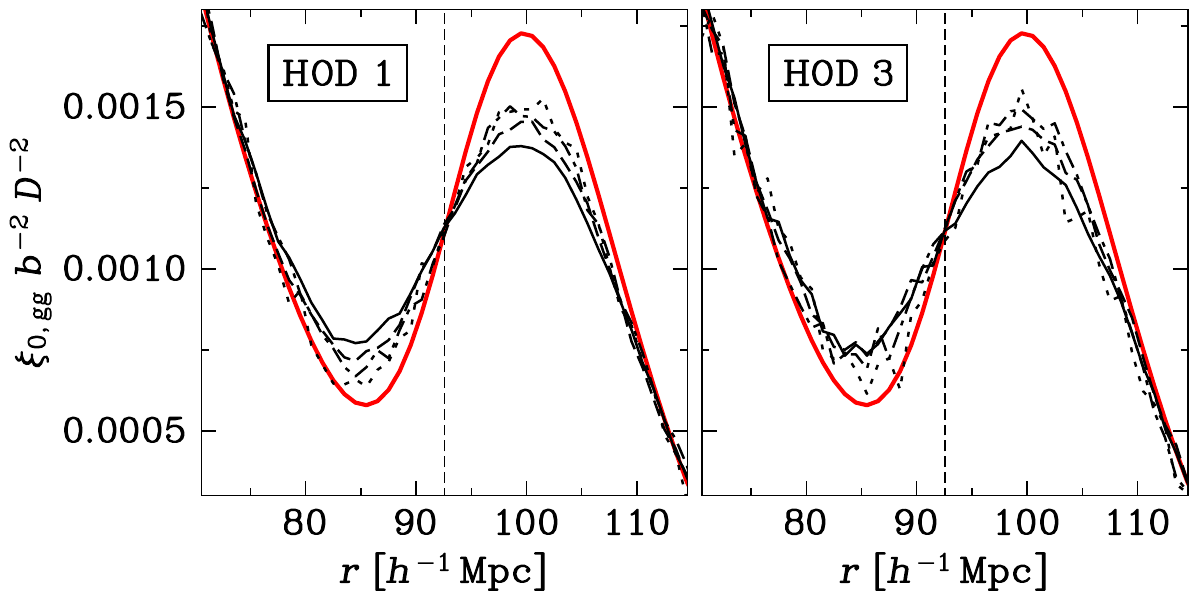}
\caption{As \cref{fig:xihr}, but for the galaxy 2PCF $\xi_{0,\rm gg}$ in real space. Each panel refers to the samples with the specified HOD model.}
\label{fig:xigr}
\end{figure}

In order to better display the relevant results, we plot in \cref{fig:xihr,fig:xihzx,fig:xigr,fig:xigzx} the 2PCF rescaled, in real space, by the linear bias factor $b$ and the growth factor $D$.
In redshift space, a further rescaling by $F_{\rm K}$ is included.
We also plot, with a red continuous line, the linear 2PCF evaluated at $z=0$ and calculated assuming the fiducial cosmology.
The dashed vertical line shows the position of the LP in linear theory at $92.57 \Mpc$.
The jaggedness of the different curves is indicative of the level of scatter in the estimation of the 2PCF. 
Remarkably, independently of the sample size and redshift all curves cross approximately at the LP position. 

As expected, the lower the number density of the sample, the larger the level of scatter of the measured 2PCF.
It increases dramatically when the number density falls below $10^{-4} \, h^3 \, {\rm Mpc^{-3}}$, as in the case of the halo samples with the highest $M_{\rm cut}$ (lowest-right panels in \cref{fig:xihr,fig:xihzx}),
due to the increased shot-noise contribution to the covariance.
Shot-noise lowers the correlation between bins, in addition to raising the uncertainties.
We found that the detection of the LP becomes challenging
for number densities less than ${\sim}\,10^{-5} \, h^3 \, {\rm Mpc^{-3}}$.
We do not consider mass cutoffs resulting in samples with a number density lower than this threshold at all redshifts.
Noteworthy, as mentioned above, these high-mass halos are expected to contribute negligibly to the \emph{Euclid} galaxy-clustering probes.

\subsection{\label{ssc:covariance}Two-point correlation function covariance matrix}

In order to estimate the LP and its error from the halo and galaxy 2PCFs, we need to know the 2PCF covariance matrix.
Ideally, this would be determined from a large sample of simulations or mocks reproducing the FS1. 
However, at these scales and given the idealized conditions with which we are working, we can resort to a well-tested and widely employed approximation.

At large scales (${\sim}\, 100 \Mpc$) and for small bin sizes ($\Delta s /s \ll 1$), the Gaussian-Poisson approximation for the covariance was successfully tested against $N$-body simulations, halo mocks, and galaxy mocks \citep{2008PhRvD..77d3525S,2009MNRAS.400..851S,2016MNRAS.457.1577G,2019MNRAS.482.1786L}.
\begin{figure}[tbp!]
\centering
\includegraphics[angle=0,width=1.0\hsize]{Images/xi_rescaled_legend_larger.pdf}
\includegraphics[angle=0,width=1.0\hsize]{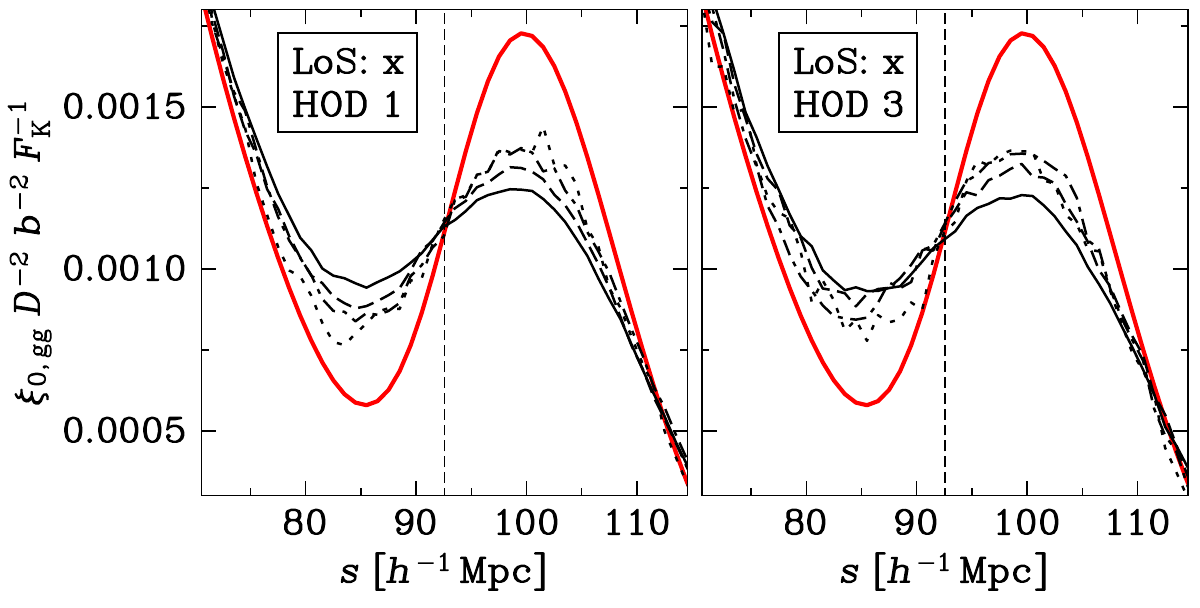}
\caption{As \cref{fig:xihzx}, but for the galaxy 2PCF $\xi_{0,\rm gg}$ in redshift space. Each panel refers to the samples with the specified HOD model.}
\label{fig:xigzx}
\end{figure}

In redshift space and within the Gaussian-Poisson approximation, the 2PCF monopole covariance between the $i$th and the $j$th bins, 
\begin{equation}
C_{ij}=\frac{1}{V}\int_0^\infty\mathrm{d}k\;\frac{k^2}{2\pi^2} \, \Bar{j_0}(k\,s_i) \, \Bar{j_0}(k\,s_j)\,\sigma_P^2(k)\;,
\label{eq:cov}
\end{equation}
where $V$ is the total volume covered by the catalogue and
\begin{align}
\sigma_P^2(k)&=\int_{-1}^1\mathrm{d}\mu \; \left[\,\left( b+f \,\mu^2\right)^2D^2\,P_{\rm lin}(k)+\frac{1}{n}\,\right]^2\;.
\label{eq:sp2z}
\end{align}
We have introduced $P_{\rm lin}(k)$, the linear power spectrum at redshift zero, and $\mu$, the cosine of the angle between the wave vector $\vec{k}$ and the LoS. Finally, we used $ \bar{j_{0}}$, the bin-averaged zeroth-order spherical Bessel function, 
\begin{flalign} 
	\bar{{j}_0}(k\, s_i) &\equiv \frac{1}{V_s(s_i)} \int_{s_{i-}}^{s_{i+}} \int_{0}^{\pi} \int_{0}^{2 \pi}    \mathrm{d}s\, \mathrm{d}\theta\, \mathrm{d}\phi\, s^2 \, \sin(\theta) \, j_0(k\, s)\,.
    \label{eq:jobar}
\end{flalign}
Here $V_s(s_i)$ is the volume of the radial shell of thickness $\Delta s$ between $s_{i-}$ and $s_{i+}$, with  $s_{i\pm} = s_i\pm\Delta s/2$, and $j_0$ is the zeroth-order spherical Bessel function. 
Simply setting $f \rightarrow 0$ in \cref{eq:sp2z} yields the 2PCF covariance in real space.

The covariance $C_{ij}$ characterizes the uncertainties and the correlations between bins. 
It is worth discussing the effects of changing the various terms, i.e., the survey volume, the number density, and the power spectrum.
The volume of the survey simply scales the overall amplitude.
The amplitude of the linear power spectrum with respect to the inverse of the number density is important to assess the relevance of the off-diagonal covariance terms. 
Indeed the integral in \cref{eq:cov} vanishes when the last term is constant in $k$, $i \neq j$ (i.e. for different bins) and the bins do not overlap, we prove this explicitly in the appendix.
Expanding the square in the expression of $\sigma_P^2(k)$, \cref{eq:cov} splits into the sum of three terms. 
One term is proportional to the inverse square of the number density and does not depend on $k$;
thus, it only appears on the diagonal of the covariance matrix.
Consequently, samples with smaller number density correspond to 2PCF covariances more peaked on the diagonal.

\begin{figure}[tbp!]
\centering
\includegraphics[angle=0,width=1.0\hsize]{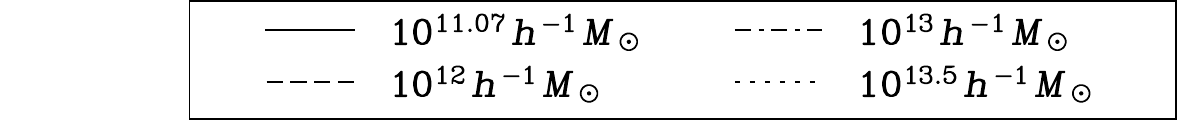}
\includegraphics[angle=0,width=1.0\hsize]{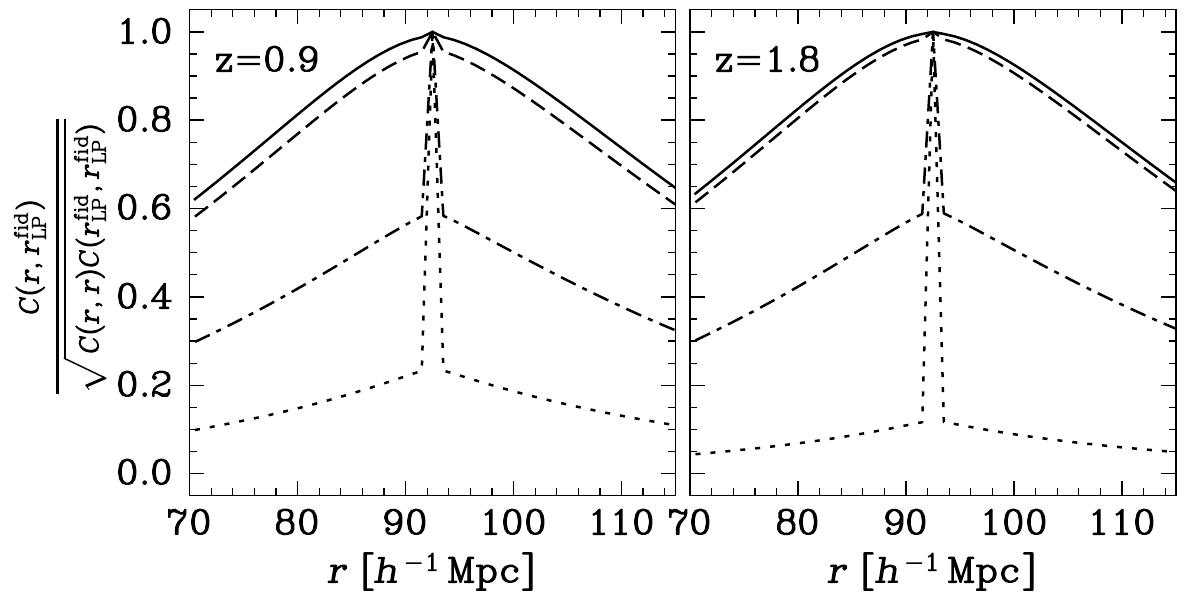}
\caption{Slices of the correlation matrix of the real-space halo samples at redshift 0.9 (\emph{left panel}) and 1.8 (\emph{right panel}) sampled in bins of $1\Mpc$. One scale is fixed to $r_{\rm LP}^{\rm fid}$.  Lines with different styles refer to the catalogues with the mass-cut selection stated in the legend.}
\label{fig:cor}
\end{figure}

\Cref{fig:cor} highlights this effect.
It compares slices of the correlation matrices of the 2PCF for various catalogues of halos in real space for the highest-redshift and lowest-redshift snapshots.
We compute the covariances in bins of $1\Mpc$.
To obtain the correlation, we normalise each covariance element to the corresponding diagonal elements.
In the plots, we arbitrarily fixed one scale to the fiducial value of the LP from linear theory.
In this context, this choice has no particular meaning, as the purpose is purely illustrative.
The black lines are the results for the halo samples with different mass cuts.
\cref{table:samhal} shows that the number density changes by several orders of magnitudes between the catalogues with the highest and the lowest mass cut.
This causes the decrease in correlation that follows the growth in $M_{\rm cut}$ depicted in \cref{fig:cor}.

This effect is appreciable in the 2PCF estimated from the Flagship simulation.
Due to the lack of correlation (i.e., smaller off-diagonal terms), the scatter between bins increases significantly for lower number densities.
Furthermore, comparing the galaxy 2PCF of the HOD 1 and 3 samples in \cref{fig:xigr,fig:xigzx} while looking at the values in \cref{table:samgal} highlights this effect.
The bias in the two samples is similar, but the number density differs by a factor of two, while the other terms in the covariance remain the same.
As a result, the 2PCF is smoother for HOD 1 and more scattered for HOD 3.
The larger scatter of the HOD 3 samples is due to both an increase of the bins' variances and a decrease of the correlation between bins.
Another example is the high increase in the scatter of the halo 2PCF for the lowest mass cutoff (see \cref{fig:xihr,fig:xihzx}).
Again, the shot noise becomes the dominant term and the covariance tends to diagonalise.

In order to compute the covariance \cref{eq:cov}, we need to provide a value for the linear bias $b$.
Following standard practice \citep{2011PhRvD..84d3501S,2016MNRAS.455.2474A}, we estimate $b$ from the ratio, in the scale range $30\textrm{--}80\Mpc$, between the tracer real-space 2PCF and the linear-theory prediction of the matter 2PCF.
For the halo samples, we compare the results with those obtained from the power spectrum.
We compute the power spectrum of the simulation catalogues using the \texttt{PowerI4} package\footnote{\url{https://github.com/sefusatti/PowerI4}} \citep{2016MNRAS.460.3624S}.
We then estimate the bias from the ratio of the halo power spectrum of the simulation and the matter power spectrum computed in linear theory in the $k$ $0.005\textrm{--}0.05 \, h\, {\rm Mpc}^{-1}$.
We observe consistency at the level of  $\sim2\%$ between the bias as measured through the 2PCF and through the power spectrum.
For galaxy samples, we refer instead to the results on $b_1$ listed in Table 4 of \citetalias{EP-Pezzotta}. 
For the HOD 1 and 3 samples respectively, we found agreement to better than  $1\%$ and $2\%$ between our bias derived from the 2PCF and the bias from \citetalias{EP-Pezzotta}.

We emphasise that, given our goals, the bias enters only in the calculation of the covariance matrix. 
Thus, this step would be unnecessary when deriving the covariance from mock catalogues. More importantly in Section \ref{ssc:covres}, we demonstrate through extensive testing that the LP estimation is highly insensitive to the covariance misestimation.

\subsection{\label{ssc:lpfit} Linear Point estimation}

A key feature of the LP is that it can be estimated, whether from simulations or observed clustering data, in a cosmological model-independent way.
In \cite{2018PhRvD..98b3527A}, it was proposed to use a simple polynomial interpolation to estimate the LP and it was shown that this can recover the LP position without introducing relevant systematic biases.

We begin by fitting a polynomial to the Flagship 2PCFs.
To find the best-fit parameters, we use the standard linear-regression approach of simply minimizing the $\chi^2$ \citep[see e.g.][Chapter 15]{10.5555/1403886}. 
For concreteness in the following we will always show equations in redshift space but the same procedure applies in real space.
We fit the 2PCF monopole with a polynomial of degree $M$, so that
\begin{equation}
\xi^{\rm fit}_{0, XX}(s)=\sum_{j=0}^M\theta_j \, s^j\;,
\label{eq:poly}
\end{equation}
where $\theta_j$ are the parameters of the polynomial.
Under the assumption of a Gaussian likelihood, which, with the aid of survey mocks, was verified to be a good approximation \citep{2018PhRvD..98b3527A}, 
the equations simplify greatly and a convenient matrix formalism can be adopted to solve them \citep[see][Chapter 15]{10.5555/1403886}.

We then search for the positions of the peak and the dip by examining the roots of the first derivative of \cref{eq:poly}, $\diff \xi^{\rm fit}_{0, XX}/\diff s$. 
To highly reduce the risk of false detections, we exclude solutions where the peak or dip falls outside a fixed range\footnote{The range was taken to be within ${\sim}\, 15 \Mpc$ of the linear prediction for the peak and dip in the fiducial FS1 cosmology.
Notice that this basically coincides with the range of scales considered.
Solutions outside this range are meaningless as they are just given by extrapolation.
More care is needed when the true underlying cosmology is not known, as in the case of real data with low signal to noise ratio.}.
Finally, we compute the LP as the mean point between the peak and dip.

Several works found that the LP defined in this way shows a secular evolution with redshift of at most of ${\sim}\, 1\%$ \footnote{Some results found slightly larger deviations. This may be due to simulation inaccuracies (see discussion on Section II.B.2 of \citealp{2023PhRvD.107l3506A}).}.
Hence, following standard practice, we multiply the LP by 1.005 to obtain an estimate consistent with the linear theory LP at the 0.5\% level \citep{2016MNRAS.455.2474A}. Moreover notice that the accuracy of N-body simulations is not better than $0.5\%$ (see \cite{2021PhRvD.104d3530N}, Appendix C). It would then be inconsistent to claim an accuracy superior than the one of the reference tools used for the validation of the LP.

The statistical error associated to the LP derives from the propagation of uncertainties of the polynomial coefficients \citep{2018PhRvD..98b3527A,2021JCAP...01..009P}, it is
\begin{equation}
\sigma_{s_{\rm LP}}=\sqrt{\nabla^{\rm T} s_{\rm LP}\left(\vec{\hat\theta}\right) \, C_\theta \, \nabla s_{\rm LP}\left(\vec{\hat\theta}\right)} \; .
\end{equation}
This operation involves the covariance matrix of the polynomial coefficients $C_\theta$ and the derivatives of the LP estimate with respect to the coefficients $\nabla s_{\rm LP}\left(\vec{\hat\theta}\right)$, calculated around the best-fit solution $\vec{\hat\theta}$.
The LP position is a complicated function of the coefficients, so we compute its derivatives numerically \footnote{We use a routine in Mathematica that we tested to give results consistent with the five-point stencil \citep{2021JCAP...01..009P}.}.

\subsection{\label{ssc:validation} Validation of the Linear Point estimation}

In principle, one could just fit the polynomial to the simulated 2PCFs, requiring the $\chi^2$ to be compatible with the expectation given by the number of degrees of freedoms of the fit. 
However, a more effective procedure can be employed based on testing the polynomial estimator on a large set of 2PCFs mocks \citep{2018PhRvD..98b3527A}. 
In this way it is easier to identify the optimal fitting set-up. We search for the binning scheme, the range of scales, and the polynomial order that provide the best compromise between the smallest statistical error and a small-enough estimation bias.
However, since periodic-box FS1 mocks are not available, we can use an approximate procedure, already employed in \cite{2021JCAP...01..009P}.

For each FS1 2PCF we consider, we produce 1000 simulated 2PCFs by assuming a multivariate normal distribution (verified to be a good approximation in \citealp{2018PhRvD..98b3527A}), where the covariance is given by \cref{eq:cov} and the expectation value is given by the Zeldovich approximation for the 2PCF \citep{1970A&A.....5...84Z,2015JCAP...07..001P,2010PhRvD..81b3526D,2008PhRvD..77b3533C,2016MNRAS.455.2474A}. In doing this, we use the FS1 cosmological parameters.
For completeness, we report the formula that we use to approximate the nonlinear 2PCF (notation as in \citealp{2019PhRvD..99l3515A})
\begin{equation}
    \xi^{\rm Z}(s)=\int_0^\infty \mathrm{d}k \; \frac{k^2}{2\pi^2} \, D^2 \,P_{\rm lin}(k)\,A^2\,\mathrm{e}^{-k^2\sigma_0^2}\,j_{0}(k\,s) \;,
    \label{eq:xinl}
\end{equation}
where, in real space
\begin{align}
    A^2&=b^2 \;,\nonumber \\
    \sigma_0^2&=\sigma_v^2\coloneqq\frac{1}{3}\int_0^\infty \frac{\mathrm{d}^3k}{\left(2\pi\right)^3}\,\frac{D^2\, P_{\rm lin}(k)}{k^2}\;,
    \label{eq:sv}
\end{align}
and in redshift space
\begin{align}
    A^2=& \; b^2 \, F_{\rm K}= b^2 +\frac{2b\,f}{3}+\frac{f^2}{5}\;,\nonumber \\
    \sigma_0^2=& \; \frac{\sigma_v^2}{105A^2}\Big[35b^2\left(f^2+2f+3\right)+14b\,f\left(3f^2 +6f +5\right) \nonumber \\
    &+3f^2\left(5f^2+10f+7\right)\Big] \;.
    \label{eq:aso2z}
\end{align}
Here $\sigma_v^2$ defines the one-dimensional velocity dispersion of dark matter in linear theory.
Note that we do not display the redshift dependence of $D$ and $f$.
Furthermore, \cref{eq:xinl} must be binned to reproduce our measurement.
We compute the binned nonlinear 2PCF by averaging over the volume of each bin.

This approximate procedure works because, to validate a cosmology-agnostic estimator like the polynomial we are using, the very accurate functional form of the 2PCF is not needed. 
When the polynomial is applied to the FS1 2PCF, it faithfully fits those synthetic data -- no memory of the Zeldovich approximation is retained.

With our 2PCF mocks in hand, we look for the optimal fitting set-up.
We assess several statistics to ensure that the estimator behaves as expected and produces accurate results.
We repeat the analysis, changing the bin width, the fitting range, and the polynomial order, to select the optimal configuration.
The following paragraphs summarize the criteria used for the validation (for a more comprehensive description see \citealp{2018PhRvD..98b3527A}).

\paragraph{Minimum bias\\ } 
We check that the average of the LP estimates agrees with the fiducial value, i.e., the LP of $\xi^{\rm Z}(s)$. 
Identifying $\bar{s}_{\rm LP}$ with the mean LP from the mocks, we require that $(\bar{s}_{\rm LP} - s^{\rm fid}_{\rm LP})/\bar{\sigma}_{s_{\rm LP}} \le 0.2$, where $\bar{\sigma}{s_{\rm LP}}$ is the mean LP error from the mocks\footnote{Using the standard deviation estimated from the mocks would not make a relevant difference, as it agrees with $\bar{\sigma}{s_{\rm LP}}$ at less than $6\%$ level.}. 
This statistic is commonly known as \enquote*{figure of bias}. 

\paragraph{$\chi^2$ distribution\\} 
In \cref{ssc:lpfit}, we explain that we exploit the $\chi^2$ minimization procedure to find the best-fit polynomial coefficients. 
Therefore the distribution of $\chi_{\rm min}^2$ from the mocks needs to be consistent with a $\chi^2$ distribution with $N_{\rm dof}$ degrees of freedom (i.e., the number of bins minus the number of polynomial parameters).\\
For each mock, we compute
\begin{equation}
\chi^2\coloneqq \sum_{i=1}^{N_{\rm bins}}\sum_{j=1}^{N_{\rm bins}} \; \left[\xi^{\rm fit}_{0}(s_i)-\xi^{\rm mock}_{0}(s_i)\right]C_{ij}^{-1}\left[\xi^{\rm fit}_{0}(s_j)-\xi^{\rm mock}_{0}(s_j)\right] \;,
\label{eq:chi2}
\end{equation} 
where $\xi^{\rm fit}_{0, XX}(r_i)$ is the fitted polynomial, $\xi^{\rm mock}_{XX}$ is the mock 2PCF monopole, and $X$ stands for the tracer. 
We employ a Kolmogorov–Smirnov test to verify that the $\chi_{\rm min}^2$ distribution from the mocks is consistent with the expected distribution (the p-value of the test is required to be always larger than 1\%). 
This test fails if the polynomial is not a good fit to the data. This can happens if, for instance, the range of scales used for the fit is too large or the polynomial degree is too small.

\paragraph{Acceptance rate\\}
The pipeline fails when the polynomial lacks stationary points within the acceptable range of scales. 
In this case the polynomial estimator does not detect the LP.
We count the fraction of successes on the 1000 mocks.
We favour set-ups with a higher acceptance rate.
Note that the acceptance rate does not directly depend on the actual value of the LP nor on its uncertainty. 
\vspace{1cm}

To be selected, a fitting set-up must returns unbiased LP results and a distribution of $\chi_{\rm min}^2$ compatible with the theoretical expectation (i.e., the polynomial should be a good fit to the mocks).
Multiple configurations could pass the tests and be considered valid.

Among different valid set-ups, when dealing with observed data or low-signal-to-noise synthetic data, we would choose the set-up that provides the highest acceptance rate and the lowest uncertainty (i.e., the highest \enquote*{figure of merit}).
Usually, this implies selecting the lowest admissible polynomial order and the largest possible range of scales. In any case we anticipate that, in all the cases considered in the present analysis, the mock acceptance rate will always be 100\%.

In this work, we are not looking for strict error minimization, as the snapshots of the FS1 simulation have a cosmic and sample variance much smaller than that expected from \emph{Euclid}. 
Therefore, even if the LP error is not the minimum possible, it will be always much smaller than the \emph{Euclid} expected one.
It follows that the LP results we obtain will be appropriately informative with respect to the future \emph{Euclid} galaxy clustering data. 
We thus opt to use, for simplicity, a small number of different fitting set-ups.

\section{ Results}
\label{sc:res}
\begin{figure}[tbp!]
\centering
\includegraphics[angle=0,width=1.0\hsize]{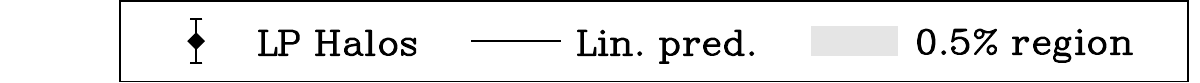}
\includegraphics[angle=0,width=1.0\hsize]{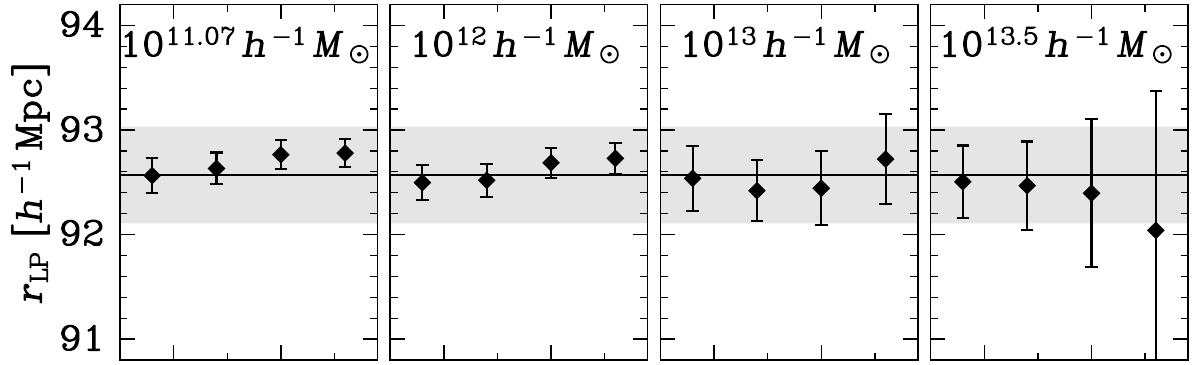}
\includegraphics[angle=0,width=1.0\hsize]{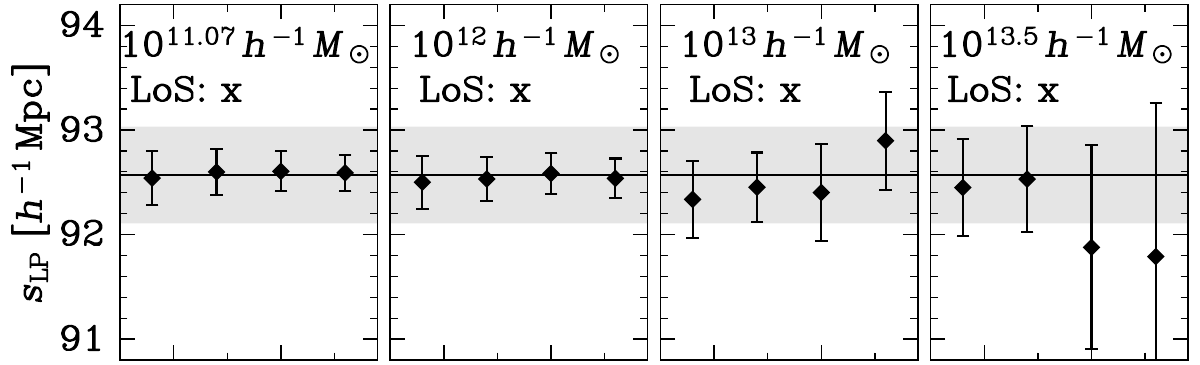}
\includegraphics[angle=0,width=1.0\hsize]{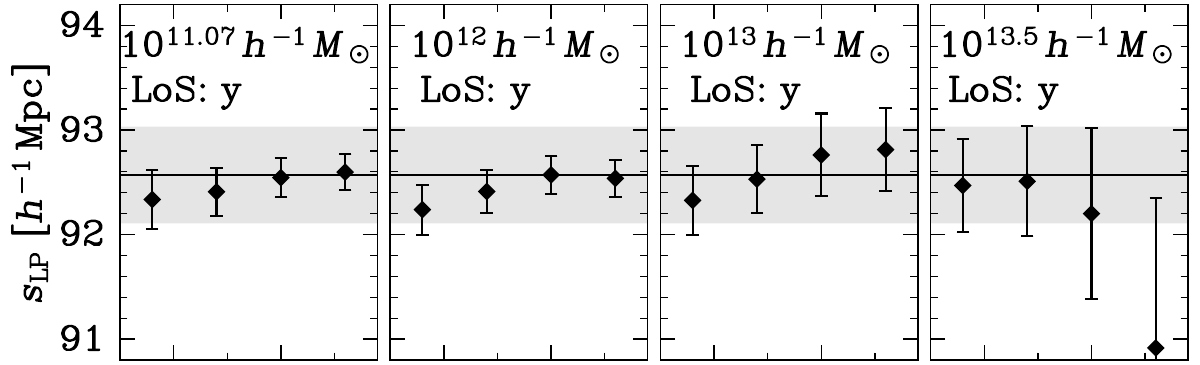}
\includegraphics[angle=0,width=1.0\hsize]{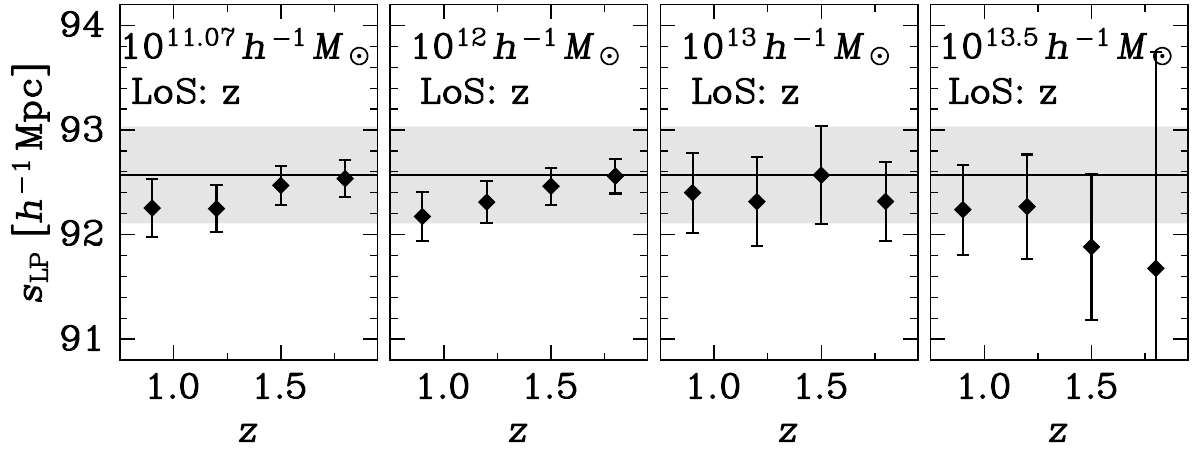}
\caption{LP values estimated from the Halo catalogues (black diamonds).  \emph{First row}: real space. \emph{Second to fourth rows}: redshift space with the LoS fixed along different coordinates, as described in the figures. Each panel refers to the specified mass selection. The black line and the shaded area mark the LP prediction from linear theory and the theoretically expected precision, respectively.}
\label{fig:lph4}
\end{figure}

In this section, we present and discuss the LP estimations we obtain from the snapshots of the FS1.

We first apply the LP-estimation pipeline to the halo catalogues in order to validate the procedure. 
This exercise will test the methodology for halos spanning a wide mass range. 
This is particularly important because it includes, for the most massive halos, cases where there are  few objects, and thus the shot noise becomes relevant and diagonalizes the covariance matrix (see \cref{ssc:covariance}).

Next, we apply the LP-estimation procedure to the FS1 galaxy catalogues. We present the results of the LP estimation, both best-fits and errors. 
We comment on their agreement with the LP prediction in linear theory and on consequent exploitation of the LP as a cosmological standard ruler to estimate cosmic distances. 

We then investigate the impact of the inaccurate knowledge of the 2PCF covariance matrix on the LP error and best-fit estimation.
We discuss the implications of our results for the future analyses employing actual \emph{Euclid} data.

We finally forecast the expected errors on cosmic distances that we expect to obtain exploiting the LP with the \emph{Euclid} galaxy data.

\subsection{Estimation of the Linear Point position: procedure validation with the \emph{Euclid} Flagship simulation halo catalogues}
\label{ssc:lphalos}

In order to estimate the LP position from the FS1 halo catalogues, we employ the validation procedure described in \cref{ssc:validation} to identify the fitting set-ups that are close to optimal.

We have verified that, setting the bin width to $2 \Mpc$, we can always find a set-up that passes the validation criteria.
The 2PCF fitting range is chosen to be approximately symmetric with respect to the fiducial value of the LP in linear theory.
We require that the range of scales fully encompasses the BAO oscillations.
The range $75\textrm{--}111\Mpc$ works well for most samples.
Only for the halo catalogues with the highest mass cut, $M_{\rm cut}=10^{13.5} \Ms$ did we need to enlarge it to $72\textrm{--}114\Mpc$ to satisfy the validation conditions.
For these samples, the larger scatter of the 2PCF and the nearly diagonal 2PCF covariance matrix imply that a larger scale-range better constrains the polynomial coefficients.

The final parameter that is determined through the validation procedure is the order of the polynomial. 
In the halo samples we consider the number of halos varies by a few orders of magnitude. As commented in \cref{ssc:meas,ssc:covariance}, this difference has a strong impact on the 2PCF covariance matrix.
Hence, different polynomial orders need to be employed for different halo samples.
We verified that the validation conditions are passed at all redshifts if we set the polynomial order to nine for the first two mass cuts, $M_{\rm cut}=10^{11.07}\Ms$ and $M_{\rm cut}=10^{12}\Ms$, 
to eight for $M_{\rm cut}=10^{13}\Ms$ and to five for $M_{\rm cut}=10^{13.5}\Ms$.

Once the optimal set-ups are found for all the halo samples, we apply them to the FS1 halo 2PCFs in order to estimate the LP position. 
We found that the set-up found with the procedure explained in \cref{ssc:validation} always works properly, i.e., the polynomial fit is always a good fit to the relevant FS1 halo 2PCFs (for a detailed discussion see \cref{app:fit}). 
After this final validation step, we can discuss the LP results we obtained.

\Cref{fig:lph4} summarises the outcomes of our analysis of the halo samples in real space (first row) and redshift space (second to fourth rows). Each panel shows, for a specific mass cut, the LP values as a function of redshift recovered with the method detailed in \cref{ssc:lpfit}.
The minimum halo mass increases moving from  left  to  right across the panels.
The results are consistent with the LP value predicted from the 2PCF computed in linear theory $r_{\rm LP}^{\rm lin}=92.57\Mpc$, marked by the horizontal black lines in the figure.
The shaded grey area spans the uncertainty in the LP bias $\pm0.5\%$ that was mentioned above. 
Therefore, if the LP estimations from FS1 halos are consistent with the grey area, they confirm that the nonlinear corrections given by the considered halo samples are below $0.5$\% (e.g., \citealp{2016MNRAS.455.2474A,2021JCAP...01..009P,2021PhRvD.104d3530N}).

\Cref{fig:lph4} shows that, in real space, the LP is always consistent at $1\sigma$ with the grey area. Moreover, it is often consistent with the LP linear prediction itself.
For low-mass halos we detect a barely noticeable trend --  the LP is slightly smaller at lower redshift than at higher redshift. This is consistent with the findings of \cite{2016MNRAS.455.2474A}.
The trend is not evident for higher-mass halos, perhaps because their abundance is getting smaller. To derive a meaningful conclusion would require an even larger $N$-body simulation.
In redshift space, analyses along different LoS provide similar results.
The errors are consistent with the mean errors obtained from the validation procedure.
This further confirms the validity of the approximations we have employed.
We report the details of the fit results in \cref{app:fit}.

\begin{figure}[tbp!]
\centering
\includegraphics[angle=0,width=1.0\hsize]{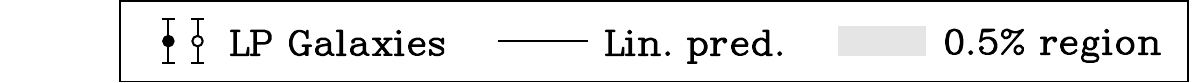}
\includegraphics[angle=0,width=1.0\hsize]{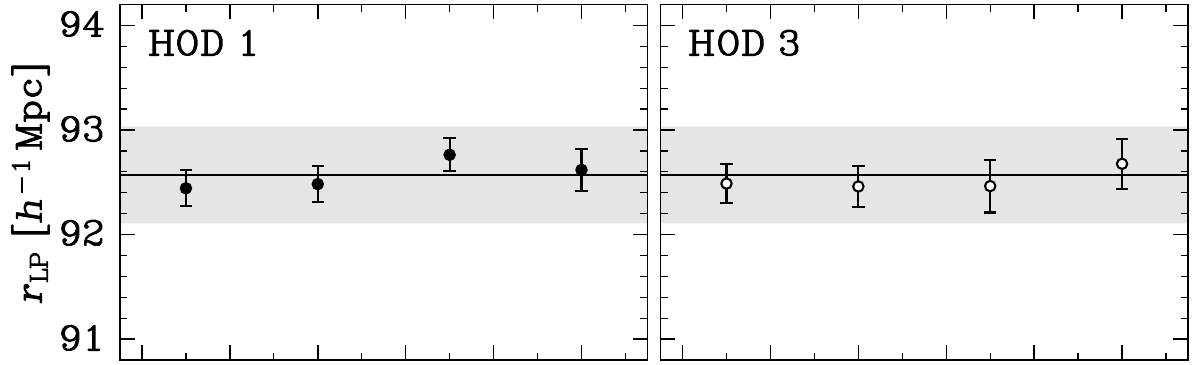}
\includegraphics[angle=0,width=1.0\hsize]{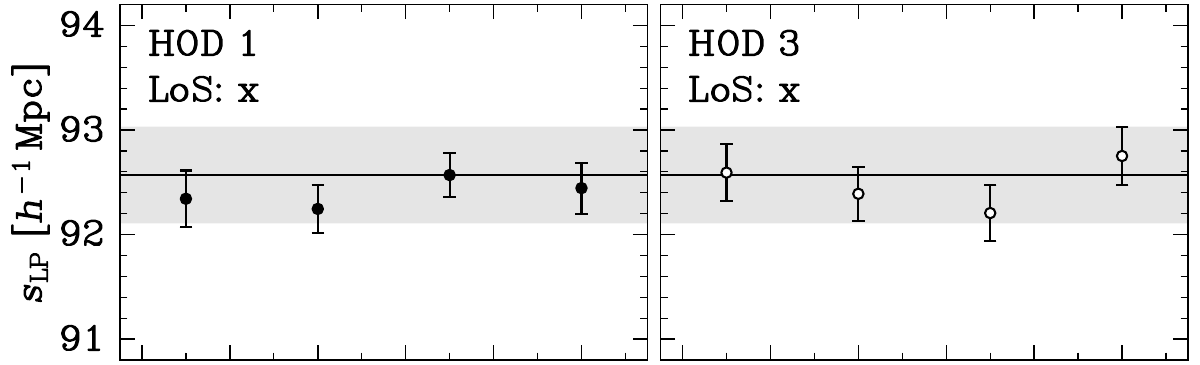}
\includegraphics[angle=0,width=1.0\hsize]{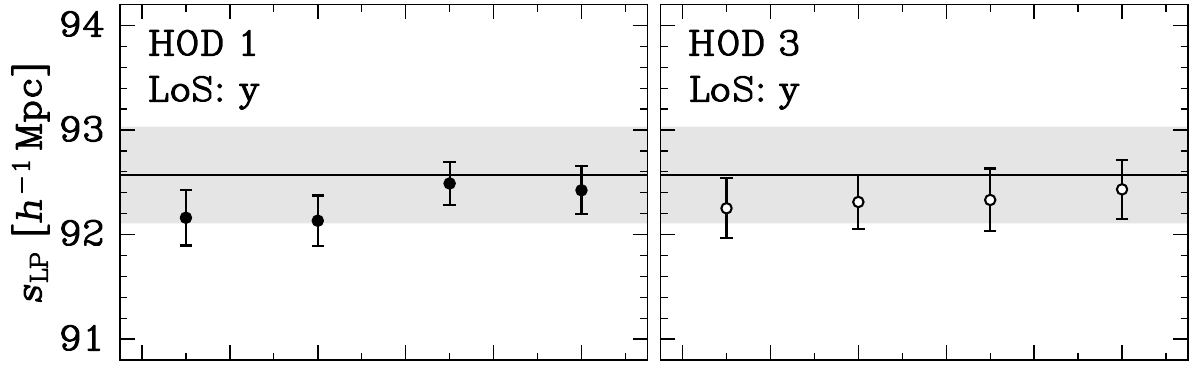}
\includegraphics[angle=0,width=1.0\hsize]{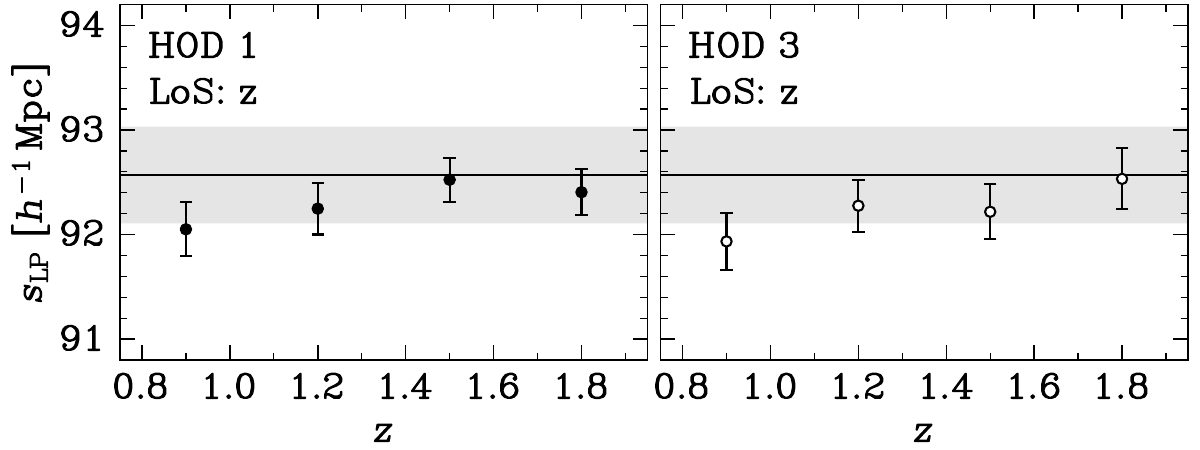}
\caption{LP values estimated from the galaxy catalogues with HOD 1 and 3 (black and white dots respectively).  \emph{First row}: real space. \emph{Second to fourth rows}: redshift space with the LoS fixed along different coordinates, as described in the figures. The left panel refers to the HOD 1 model and the right panel to the HOD3 one. The black line and the shaded area mark the LP prediction from linear theory and the theoretically expected precision, respectively.}
\label{fig:lpg4}
\end{figure}

\subsection{Linear Point position in the \emph{Euclid} Flagship simulation galaxy catalogues}
\label{ssc:lpgal}

We can now proceed to estimate the LP position on the FS1 galaxy distributions.
We exploit the validation procedure detailed in \cref{ssc:validation} to find the proper fitting set-ups both for HOD 1 and HOD 3.

By fixing the bin width to $2 \Mpc$, we can always find set-ups that satisfy the validation criteria.
The range $75\textrm{--}111\Mpc$  works for all the selected galaxy samples.
We verified that a polynomial of order seven gives us consistent results for all the galaxy 2PCFs we considered.
This is unsurprising, since the number of galaxies does not vary dramatically between samples.

\Cref{fig:lpg4} shows the LP estimates obtained from the galaxy samples as a function of redshift, in real space (first row) and redshift space (second to fourth rows) for the three LoS. 
The left column refers to the HOD model 1, and the right column to the model 3.
As in \cref{fig:lph4}, the horizontal black lines mark the LP as predicted in linear theory, while the shaded grey area shows the uncertainty in the  LP bias of $\pm0.5\%$ (see \cref{ssc:lpfit}). 

The LP from the simulated galaxies is always consistent at $1\sigma$ with the grey area and is often consistent with the LP linear prediction itself.
The obtained LP errors are similar to the mean errors obtained from mock validation procedure.
We do not see a clear trend of the LP position with redshift.
The analyses of the two HOD models give similar results, with the errors of HOD 3 being slightly larger than those for HOD 1.
This is expected since the number density of the HOD 3 galaxies is nearly half of the HOD 1 galaxies and this increases the statistical uncertainties. We report the details of the fit results in \cref{app:fit}.

We can confirm that for the  expected \emph{Euclid} galaxies, as modelled in FS1, the LP position is always consistent with its value computed in linear theory, with the expected level of accuracy.
As explained in the Introduction, this property is crucial in order to exploit the LP as a cosmological standard ruler  to measure cosmological distances in the \emph{Euclid} galaxy data.

\subsection{Covariance matrix sensitivity}
\label{ssc:covres}
A common hindrance in cosmological analysis is the computation of the covariance matrices.
As described in \cref{ssc:covariance}, in this work we estimated the covariance following the Gaussian-Poisson approximation.
\Cref{eq:cov,eq:sp2z} show that this analytical approximation depends on the fiducial cosmology and the value of the halo or galaxy bias. 
For the LP analysis presented above, imprecision in the knowledge of the linear bias could change the covariance value.

The accurate knowledge of the covariance matrix  is particularly relevant for the LP uncertainty assessment.
To quantify the impact on the errors, we repeated the fits by changing the bias value when computing the covariance.
This test also sets the required precision for linear-bias estimation.

We first shifted the bias by $\pm2\%$, corresponding to the level of agreement we found in \cref{ssc:covariance} between different linear-bias estimations.
We also investigated an extreme case, where we varied the bias by $\pm10\%$.
As a test case, we considered the galaxy samples in redshift space along a LoS in the $x$ direction.
We analysed the two galaxy samples with the highest and the lowest number densities; this implies we are considering the lowest and highest redshift bins respectively. 
The results for the other redshifts should interpolate between these two cases\footnote{We also re-run the validation of the LP estimator for the new values of the bias.}.
We are thus focusing on the catalogues at $z=0.9$ with the HOD model 1 and at $z=1.8$ with the HOD model 3, respectively.
For the former, the estimated errors change by $-13\%$, $-3\%$, $+3\%$, and $+14\%$ for shifts in the bias of $-10\%$, $-2\%$, $+2\%$, and $+10\%$ respectively.
In the latter case, the errors changes by $-6\%$, $-1\%$, $+1\%$, and $+7\%$ for the same shifts.
The most relevant difference between the two cases is the number density.
The catalogue with the HOD model 1 at $z=0.9$ has a number density one order of magnitude larger than the one with HOD 3 at $z=1.8$ (see \cref{table:samgal} for reference).
Indeed, the term proportional to $1/n_g^2$ in the covariance matrix does not depend on the bias, as shown in \cref{eq:sp2z}.
This implies that variations in the bias are less impactful when the covariance term proportional to $1/n_g^2$ is larger (provided it is not negligible).

In the forthcoming analysis of \emph{Euclid} data, we will have access to more precise estimates obtained from mock realisations (e.g., \citealp{2017MNRAS.465.4658M,2019MNRAS.482.1786L}).
Even if the mocks will be somehow based on a fit to the observed data, the covariance matrix will always be, at some level, model and parameter dependent (for the impact of the covariance matrix parameter dependence see \citealp{2021MNRAS.500.2532B}).
It is thus instructive to see which information we can obtain on the LP if we are in the extreme case of being agnostic about the 2PCF covariance matrix.

The 2PCF covariance matrix impacts our analysis in a few relevant ways: through the validation of the LP estimator (see Section \ref{ssc:validation}), determining the polynomial fit and the assessment of the LP statistical uncertainty.
To test how much the LP estimates depend on the covariance, we repeated the fits without including the covariance, i.e., weighting the bins equally.
Moreover, we are agnostic about the appropriate fitting set-up to choose.

For this exercise we selected four catalogues that represent the extreme cases in terms of number density and bias for both halos and galaxies.
Namely, we picked the halo samples with $M_{\rm cut}=10^{11.07}\Ms$ at $z=0.9$ and with $M_{\rm cut}=10^{13.5}\Ms$ at $z=1.8$, and the galaxy samples obtained with the HOD model 1 at $z=0.9$ and with the HOD model 3 at $z=1.8$.
These samples have the highest and the lowest value of number density and bias (see \cref{table:samhal,table:samgal} for reference).

We ran a suite of fits on these samples, changing the fitting range and the degree of the polynomial.
We tested polynomials of order 9, 7, and 5 on all catalogues, and fitting ranges of 36, 42, 54, and $66 \Mpc$ for the halo samples with $M_{\rm cut}=10^{13.5}\Ms$ at $z=1.8$, while we used 30, 36, 48, and $60\Mpc$ for the other three.
We kept the centre of the interval fixed at $93 \Mpc$, roughly the scale of the LP.
We set the shortest interval to the lowest range over which is possible to identify the peak and the dip.
We appraised the stability of the fit by taking as reference the results obtained with the optimal fitting set-up and the covariance weighting.

For the two galaxy samples and for the halo sample with the lowest mass cut, the variation in the best-fit value of the linear point is minimal. 
The maximum shift on these three samples is  $0.07\%$ for the halo with $M_{\rm cut}=10^{11.07}\Ms$ at $z=0.9$, $0.04\%$ for the HOD 1 galaxies at $z=0.9$, and  $0.18\%$ for the HOD 3 galaxy catalogue at $z=1.8$.
The results are somewhat less stable for the halo catalogue with $M_{\rm cut}=10^{13.5}\Ms$ at $z=1.8$.
In this case, we found a maximum variation of $0.9\%$ with respect to the reference value.
This larger change is expected since this catalogue represents a very extreme case of low number density, i.e.~it has very high noise.
It is important to notice that, in all cases, these fluctuations are smaller than the errors obtained from the error propagation assuming the optimal fitting set-up. 
In detail, for the catalogues at $z=0.9$, the shift corresponds to  $23\%$ of the uncertainty for the halos and to $15\%$ of the uncertainty for the galaxies.
At $z=1.8$, the shift is $71\%$ of the error for the galaxies and $57\%$ of the error for the halos.

In conclusion, even if the LP error estimation procedure requires knowledge of the covariance, 
the LP best fit is, to a high degree, model-independent and parameter-independent also from the point of view of the effects of the covariance matrix.

\begin{table}[tbp!]
\caption{Forecast of the percentual error on $s_{\rm LP}/D_V(z)$, $\sigma_{s_{\rm LP}/D_{V}(z)}$ (last column), for four redshift bins of the \emph{Euclid} spectroscopic surveys. For each bin, the table also lists the mean $z$ (first column), the width of the bin  (second column), the expected number density of H$\alpha$ emitters (third column), the volume covered (fourth column), and the bias (fifth column). }
\smallskip
\label{tab:forecast}
\smallskip
\begin{tabular}{cccccc}
\hline\hline
 & & & & &\\[-9pt]
\multirow{2}{*}{$z$} & \multirow{2}{*}{$\Delta z$} & $ n_{\rm g}$ & $V$& \multirow{2}{*}{$b$} & \multirow{2}{*}{$\sigma_{s_{\rm LP}/D_{V}(z)}$}\\
& & $[\, h^3 \ {\rm Mpc^{-3}} \,]$ & $[\cGpc\,]$ & & \\
 & & & & &\\[-9pt]
\hline 
 & & & & &\\[-9pt]
$1.0$  & $0.2$  & \SI{6.84e-4}{} & \phantom{0}\num{7.95} & $1.46$ & $1.0\%$ \\
$1.2$  & $0.2$  & \SI{5.56e-4}{} & \phantom{0}\num{9.17} & $1.61$ & $0.9\%$ \\
$1.4$  & $0.2$  & \SI{4.20e-4}{} & \num{10.08} & $1.75$ & $0.9\%$ \\
$1.65$ & $0.3$  & \SI{2.60e-4}{} & \num{16.27} & $1.90$ & $0.8\%$ \\
\hline 
\end{tabular}
\end{table}

\subsection{\Euclid Forecasts: cosmic distances with the LP standard ruler}

As mentioned in the Introduction, exploiting the Alcock--Paczynski distortions, the LP can be employed to estimate cosmic distances, i.e.~$s_{\rm LP}/D_V(z)$, without modelling late-time nonlinear effects \citep{2018PhRvL.121b1302A}. 

To predict the LP cosmic distance errors for \emph{Euclid}, we employed the procedure detailed in \cite{2023PhRvD.107l3506A}, where we input the expected redshift bins, number densities, volumes, and linear biases for \emph{Euclid}.
We took these values from the survey specifications reported in \cite{Blanchard-EP7}, just adapting them to the fiducial cosmology of the FS1 that we employ in this work.
While these specifications do not match the latest expectations for the Euclid Wide Survey, we use them to maintain consistency with previous comparable forecasts.
Basically, following the same steps as the validation procedure, we produced 1000 mock 2PCFs for each redshift bin, find the optimal fitting set-up and compute the mean error for $s_{\rm LP}/D_V(z)$ from the mocks (see \cite{2019PhRvD..99l3515A, 2023PhRvD.107l3506A} for the detailed procedure). Specifically, we generate synthetic data with Euclid-like characteristics under the assumption of the Zeldovich approximation. We have shown that this provides an excellent description of the nonlinearities affecting the LP estimation, within Euclid’s expected statistical uncertainties  \citep{2016MNRAS.455.2474A, 2021JCAP...01..009P}.
We highlight that it is now crucial to optimize the fitting set-up in order to minimize the LP statistical uncertainty. 
For all the redshift bins, this goal can be achieved by employing a quintic polynomial, with a fitting range\footnote{As shown in \cite{2018PhRvD..98b3527A} bin widths $\le 3$ Mpc/h give unbiased results. In order to speedup the computation, we used a 2PCF bin width of $3$ Mpc/h. The range of scales we tested are thus multiples of this bin width.} of width $42 \Mpc$.

We summarise the results in \cref{tab:forecast}. 
Interestingly it shows that, by exploiting the LP standard ruler with the \emph{Euclid} mission, we expect to measure cosmic distances at the ${\sim}\, 1$ \% precision without the need to model late time nonlinearities.

Some further comments on \cref{tab:forecast} are in order. The relative errors have been rounded up.
We do not report the mock acceptance rate as it is always $100$\%.
Since the expected volume of each \emph{Euclid} redshift bin is much smaller than the volume of a single FS1 snapshot, the forecasted statistical uncertainties are 3 to 5 times larger than the ones we can read from \cref{fig:lpg4}.
Finally we warn the reader that a similar computation was performed in \cite{2023PhRvD.107l3506A}. 
In this work, we find slightly smaller errors. This is because in \cite{2023PhRvD.107l3506A} some input values for the linear galaxy-bias were not properly assigned.

Observational effects that may influence the forecast uncertainties, such as the impact of the survey footprint, galaxy selection functions, and redshift errors, are the subject of a separate study that will be presented in forthcoming papers.

\section{\label{sec:conc}Conclusions}

The LP is a peculiar feature of the clustering correlation function.
It is the mid-point position between the peak and dip of the two-point correlation function, found at ${\sim}\, 100\Mpc$.
Since it has very weak sensitivity to late-time nonlinear effects and is independent of the primordial power spectrum parameters, it can be simply employed as a cosmological standard ruler. 
Hence, it allows us to measure cosmological distances without modelling late-time nonlinearities \citep{2018PhRvL.121b1302A}.

Given the properties of the LP standard ruler, its exploitation with the future \emph{Euclid} data is of great interest for cosmology. 
The first step in this direction was to evaluate the accuracy of the LP with expected \emph{Euclid}-observed objects. 
This is the main goal of this paper: focusing on the \emph{Euclid}-observed redshifts, we scrutinized the LP properties with the expected \emph{Euclid} galaxies. 
This non-trivial task could be accomplished thanks to the \emph{Euclid} Flagship simulation. 
We considered the Flagship I simulation snapshots, in order to start with the investigation of theoretical effects before adding the specific \emph{Euclid} observing conditions (e.g., survey geometry, radial selection function, {\it etc.}).
We analysed the LP in real and redshift space. 
We first considered halos of different mass to validate the LP-estimation procedure with FS1 and then the real goal of this work: the expected \emph{Euclid} galaxies. 
By investigating the behaviour of the LP for galaxies in real and redshift space, we showed that the LP is always very close to its value in the linear correlation function. 
Indeed the LP idea is that it is weakly affected by nonlinearities, its stability is not the result of random and potentially dangerous (if not understood) cancellation of nonlinear effects.

The LP features imply that it can be simply estimated with a cosmology-independent and 2PCF-model-independent methodology. 
Following \cite{2018PhRvD..98b3527A}, we employed here one based on a simple polynomial estimator (but other estimators could be chosen, for instance it would be very interesting to exploit Gaussian processes). 
With the aid of 2PCF simplified mocks, we validated the estimator for all the redshift snapshots, halo masses, and galaxy models compatible with the \emph{Euclid} expectation (encoded in the Flagship simulation).

Once the estimator was validated with the simplified 2PCF mocks, we used it to estimate the LP from halos of mass from $10^{11.07}\Ms$ to $10^{13.5}\Ms$. 
The procedure worked successfully for all the considered halo populations. 

For galaxies we considered the HOD prescriptions used to populate the Flagship halos with \emph{Euclid}-like galaxies. 
In particular, two specific models were employed, i.e., HOD 1 and HOD 3.
The LP approach is meant to be maximally agnostic about the true values of the cosmological parameters, halo mass, and galaxy types (in foreseeing application to the future \emph{Euclid} observed data, where the parameter values are unknown).
For this reason it quotes a $0.5\%$ uncertainty in the bias \citep{2016MNRAS.455.2474A,2020PhRvD.101h3517O,2023PhRvD.107l3506A}. 
We found the LP position, estimated from the 2PCF of the \emph{Euclid} Flagship objects, always lay within this error band, and, for most of the considered cases, performed even better.
From the theoretical point of view, we thus found that the LP can be safely employed as a cosmological standard ruler with the future \emph{Euclid} galaxy data.

In the analysis we resorted to the well-known Gaussian-Poisson approximation to estimate the 2PCF covariance (needed for the LP estimation).
We needed to estimate a value for the halo and galaxy biases to use this approximation.
This source of uncertainty is not a concern for our investigation as we found that we do not need an accurate determination of the bias parameter.

The LP probe aims to be, to the extent possible, cosmological model-independent. 
In this regard, it is interesting to analyse the sensitivity of the LP best-fit to the 2PCF covariance matrix. 
We found that even a very agnostic assessment of the covariance matrix does not meaningfully bias the LP best-fit.

Certainly, next steps will entail taking into account \emph{Euclid}-specific features and observing conditions (e.g. galaxies on the lightcone \citealp{EuclidSkyFlagship,2022A&A...661A..90R}). 
As a first simple result in this direction, we assessed the forecasted  LP statistical error given the expected \emph{Euclid} survey area, range of explored redshift, galaxy number density, and galaxy bias (as detailed in \citealp{Blanchard-EP7}).
We found that, exploiting the LP standard ruler, we expect that the \emph{Euclid} mission will be able to measure cosmic distances at the ${\sim}\, 1$ \% precision without modelling late-time nonlinearities.

\begin{acknowledgements}
FO acknowledges support by the Italian Ministry of University and Research, PRIN 2022 `LaScaLa -- Large Scale Lab', (grant no.\ 20222JBEKN), and from the European Union -- Next Generation EU.
G.D.S. acknowledges support from DOE grant DESC0009946.
A. Begnoni acknowledges support from ICSC – Centro Nazionale di Ricerca in High Performance Computing, Big Data and Quantum Computing, funded by European Union – NextGenerationEU.
M. Lattanzi is partially funded by the European Union (ERC, RELiCS, project number 101116027).
We are thankful to the Istituto Nazionale di Fisica Nucleare in Italy.
Authors would like to thank IT resources made available by ReCaS, a project funded by the MIUR (Italian Ministry for Education, University and Re-search) in the “PON Ricerca e Competitivit`a 2007–2013-Azione I-Interventi di rafforzamento strutturale” PONa3 00052, Avviso 254/Ric, University of Bari.
\AckEC  
\end{acknowledgements}

\bibliography{my, Euclid}

\begin{appendix}

\section{Covariance matrix diagonal terms}
\label{app:cov}
In this appendix we prove that the diagonal terms of the covariance matrix, \cref{eq:cov}, are null if $\sigma_P^2(k)$, \cref{eq:sp2z}, is constant in $k$.
This can be computed explicitly by writing \cref{eq:jobar} as
\begin{equation}
\bar{{j}_0}(k\, s_i)= 4\pi\,\frac{s_{i+}^2\,j_1(k\, s_{i+})-s_{i-}^2\,j_1(k\, s_{i-})}{k\,V_s(s_i)}\;.
\end{equation}
Inserting this expression into \cref{eq:cov} it becomes
\begin{align}
C_{ij}=&\frac{8}{V\,V_s(s_i)\,V_s(s_j)}\int_0^\infty\mathrm{d}k\;\sigma_P^2(k) \left[ s_{i+}^2\,s_{j+}^2\,j_1(k\, s_{i+})\,j_1(k\, s_{j+})\right. \nonumber \\ 
&+s_{i-}^2\,s_{j-}^2\,j_1(k\, s_{i-})\,j_1(k\, s_{j-})-s_{i+}^2\,s_{j-}^2\,j_1(k\, s_{i+})\,j_1(k\, s_{j-}) \nonumber \\ 
&\left.-s_{i-}^2\,s_{j+}^2\,j_1(k\, s_{i-})\,j_1(k\, s_{j+})\right]\;.
\label{eq:cov2}
\end{align}
When the term $\sigma_P^2(k)$ is independent of $k$, the integral reduces to a series of integrals of the kind,
\begin{equation}
\int_0^\infty \mathrm{d}k\; a^2\,b^2\,j_1(k\,a)\,j_1(k\,b)=\frac{\pi \, b^3}{6}\;,
\end{equation}
where we have applied the relation
\begin{equation}
\int_0^\infty \mathrm{d}k\;j_\ell(k\,a)\,j_\ell(k\,b)=\frac{\pi \, b^\ell}{2\,\left(2\,\ell+1\right)\,a^{\ell+1}}\;,
\end{equation}
with $a\geq b$ (see \citealp{watson1922treatise} Chapter 13, Sect. 42, Eq. 1). Under these condition \cref{eq:cov2} becomes
\begin{equation}
C_{ij}=\frac{4\,\pi\,\sigma_P^2}{3\,V\,V_s(s_i)^2}\left(s_{i+}^3-s_{i-}^3\right)=\frac{\sigma_P^2}{V\,V_s(s_i)}\;,
\label{eq:cov3}
\end{equation}
if $s_j = s_i$, and
\begin{equation}
C_{ij}=\frac{4\,\pi\,\sigma_P^2}{3\,V\,V_s(s_i)\,V_s(s_j)}\left( s_{i+}^3+s_{i-}^3-s_{i+}^3 -s_{i-}^3\right)=0
\label{eq:cov4}
\end{equation}
otherwise. 
Note that in \cref{eq:cov4} we assumed $s_j > s_i$ and, as mentioned above, that bins do not overlap.

\section{Fit results}\label{app:fit}

In this appendix, we report the numerical results of the fit in detail.
\cref{table:lphr,table:lpgr} show the results in real space for halos and galaxy catalogues, respectively. \cref{table:lphz,table:lpgz} show the same but in redshift space. 
For each catalogue we list the estimate of the LP and its uncertainty. 
These are the same values shown in \cref{fig:lph4,fig:lpg4}.
The LP expected from linear theory calculations with the input cosmology is $92.57\Mpc$.
The tables also show the $\chi^2$ over the number of degrees of freedom $N_{\rm dof}$ and the corresponding $p$-values.

In three out of 96 measurements, we found a $p$-value smaller than $0.01$.
This frequency is roughly three times above the expectation.
It seems to be in contrast with the results of the validation procedure (see \cref{ssc:validation}).
The three `bad-fit' results come at different redshifts, coordinate spaces, and tracers: one for galaxies HOD 3 in real space at $z=0.9$, one for halos $M_{\rm cut}=10^{11.07}\Ms$ in redshift space LoS $x$ at $z=1.5$, and one for galaxies HOD 1 in redshift space LoS $z$ at $z=1.2$.
The best fits and uncertainties do not show significant deviations from the expectation given by the validation procedure. 
By visual inspection, the fits do not show appreciable pathological behaviour.

To test whether these results are statistical flukes or hints of an inconsistency between the validation procedure and the simulation, we performed a simple check.
We repeated the whole analysis, from the validation to the fit, by shifting the range of scales up and down of $1\Mpc$, i.e., we set the interval to $74\textrm{--}110\Mpc$ and $76\textrm{--}112\Mpc$ instead of $75\textrm{--}111\Mpc$.
A so small change in the considered range of scales should not have any relevant impact on the result. This was also confirmed by the validation runs with these ranges of scales.
We found that this simple operation solves the issue.
The fits over the shifted ranges of scales provide consistent results and have a $\chi^2$ value within the expectation.
Additionally, we also check that changing the set-up by using a different polynomial order or a larger binning also solves the issue.
Thus, we conclude that the anomalous $p$-values are very likely a statistical fluke.

\begin{table}[tbp!]
\caption{Polynomial fit results for halo samples in real space. For each redshift (first column) and mass cut-off (second column) the table lists: the LP best-fit values and uncertainties (third column), the $\chi^2$ and the number of degrees of freedom $N_{\rm dof}$ (fourth column), and the $\chi^2$'s $p$-value (fifth column).}
\smallskip
\label{table:lphr}
\smallskip
\begin{tabular}{c c c c c}
\hline\hline
  & & & &\\[-9pt]
\multirow{2}{*}{$z$} & $M_{\rm cut}$ & $\rlp$ & \multirow{2}{*}{$\chi^2/N_{\rm dof}$} & \multirow{2}{*}{$p$}\\
 & $[h^{-1} \, M_\odot]$ & $[h^{-1} \, {\rm Mpc}]$ & & \\
  & & & &\\[-9pt]
\hline 
  & & & &\\[-9pt]
\multirow{4}{*}{$0.9$}
& $10^{11.07}$           & \num{92.56 +- 0.17} & \phantom{0}$8.03/8$\phantom{0} & \phantom{0}$0.43$ \\
& $10^{12}\phantom{00}$  & \num{92.50 +- 0.17} & \phantom{0}$8.86/8$\phantom{0} & \phantom{0}$0.35$ \\
& $10^{13}\phantom{00}$  & \num{92.54 +- 0.31} & \phantom{0}$8.12/9$\phantom{0} & \phantom{0}$0.52$ \\
& $10^{13.5}\phantom{0}$ & \num{92.50 +- 0.35} & $26.62/15$ & \phantom{0}$0.03$ \\
\hline
  & & & &\\[-9pt]
\multirow{4}{*}{$1.2$}
& $10^{11.07}$           & \num{92.63 +- 0.15} & \phantom{0}$9.86/8$\phantom{0} & \phantom{0}$0.28$ \\
& $10^{12}\phantom{00}$  & \num{92.52 +- 0.16} & \phantom{0}$6.29/8$\phantom{0} & \phantom{0}\num{0.61} \\
& $10^{13}\phantom{00}$  & \num{92.42 +- 0.29} & \phantom{0}$1.11/9$\phantom{0} &  \num{>0.99} \\
& $10^{13.5}\phantom{0}$ & \num{92.47 +- 0.42} & $12.91/15$ & \phantom{0}$0.61$ \\
\hline
  & & & &\\[-9pt]
\multirow{4}{*}{$1.5$}
& $10^{11.07}$          & \num{92.76 +- 0.14} & $15.32/8$\phantom{0} & \phantom{0}$0.05$ \\
& $10^{12}\phantom{00}$ & \num{92.69 +- 0.15} & \phantom{0}$4.34/8$\phantom{0} & \phantom{0}$0.83$ \\
& $10^{13}\phantom{00}$ & \num{92.44 +- 0.36} & \phantom{0}$8.75/9$\phantom{0} & \phantom{0}$0.46$ \\
& $10^{13.5}\phantom{0}$& \num{92.39 +- 0.71} & $14.30/15$ & \phantom{0}$0.50$ \\
\hline
  & & & &\\[-9pt]
\multirow{4}{*}{$1.8$}
& $10^{11.07}$          & \num{92.78 +- 0.13} & $10.13/8$\phantom{0} & \phantom{0}$0.26$ \\
& $10^{12}\phantom{00}$ & \num{92.73 +- 0.15} & \phantom{0}$5.54/8$\phantom{0} & \phantom{0}$0.70$ \\
& $10^{13}\phantom{00}$ & \num{92.72 +- 0.43} & \phantom{0}$2.31/9$\phantom{0} & \phantom{0}$0.99$ \\
& $10^{13.5}\phantom{0}$& \num{92.04 +- 1.33} & $12.86/15$ & \phantom{0}$0.61$ \\
\hline
\end{tabular}
\end{table}

\begin{table}[tbp!]
\caption{Sames as \cref{table:lphr} but for the galaxy samples for each redshift (first column) and HOD model (second column).}
\smallskip
\label{table:lpgr}
\smallskip
\begin{tabular}{ccccc}
\hline\hline
  & & & &\\[-9pt]
\multirow{2}{*}{$z$} & \multirow{2}{*}{HOD} & $\rlp$ & \multirow{2}{*}{$\chi^2/N_{\rm dof}$} & \multirow{2}{*}{$p$}\\
 & & $[h^{-1} \, {\rm Mpc}]$ & & \\
  & & & &\\[-9pt]
\hline 
  & & & \\[-9pt]
\multirow{2}{*}{$0.9$}
& 1  & \num{ 92.44 +- 0.17 } & $13.13/10$ & \phantom{0}$0.22$ \\
& 3  & \num{ 92.49 +- 0.18 } & $25.80/10$ & \num{<0.01} \\
\hline
  & & & &\\[-9pt]
\multirow{2}{*}{$1.2$}
& 1  & \num{ 92.48 +- 0.17 } & $20.25/10$ & \phantom{0}$0.03$ \\
& 3  & \num{ 92.46 +- 0.19 } & \phantom{0}$3.98/10$ & \phantom{0}$0.95$ \\
\hline
  & & & &\\[-9pt]
\multirow{2}{*}{$1.5$}
& 1 & \num{ 92.76 +- 0.16 } & $16.93/10$ & \phantom{0}$0.08$ \\
& 3 & \num{ 92.46 +- 0.25 } & \phantom{0}$4.97/10$ & \phantom{0}$0.89$ \\
\hline
  & & & &\\[-9pt]
\multirow{2}{*}{$1.8$}
& 1 & \num{ 92.62 +- 0.20 } & \phantom{0}$7.31/10$ & \phantom{0}$0.70$ \\
& 3 & \num{ 92.68 +- 0.24 } & $17.04/10$ & \phantom{0}$0.07$ \\

\hline
\end{tabular}
\end{table}

\begin{table}[tbp!]
\caption{The same as \cref{table:lphr} but for the halo samples in redshift space for each redshift (first column), mass selection (second column), and coordinate taken as RSD LoS direction.}
\smallskip
\label{table:lphz}
\smallskip
\begin{tabular}{cccccc}
\hline\hline
 & & & & & \\[-9pt]
\multirow{2}{*}{$z$} & $M_{\rm cut}$ &\multirow{2}{*}{LoS}& $\slp$ & \multirow{2}{*}{$\chi^2/N_{\rm dof}$} & \multirow{2}{*}{$p$}\\
 & $[h^{-1} \, M_\odot]$ &  & $[h^{-1} \, {\rm Mpc}]$ & & \\
 & & & & & \\[-9pt]
\hline 
 & & & & & \\[-9pt]
\multirow{12}{*}{$0.9$}
& \multirow{3}{*}{$10^{11.07}$}
   & $x$ &  \num{ 92.54 +- 0.26 } & $11.24/8$\phantom{0} & \phantom{0}$0.19$ \\
  & & $y$ & \num{ 92.34 +- 0.28 } & $14.90/8$\phantom{0} & \phantom{0}$0.06$ \\
  & & $z$ & \num{ 92.25 +- 0.28 } & \phantom{0}$4.15/8$\phantom{0} & \phantom{0}$0.84$  \\ 
  & & & & & \\[-9pt]
& \multirow{3}{*}{$10^{12}\phantom{00}$}
  & $x$  & \num{ 92.50 +- 0.25 }  & \phantom{0}$4.22/8$\phantom{0} & \phantom{0}$0.84$\\
 & & $y$ & \num{ 92.24 +- 0.24 } & \phantom{0}$7.66/8$\phantom{0} & \phantom{0}$0.47$\\
 & & $z$ & \num{ 92.17 +- 0.23 } &  \phantom{0}$9.11/8$\phantom{0} & \phantom{0}$0.33$ \\
  & & & & & \\[-9pt]
& \multirow{3}{*}{$10^{13}\phantom{00}$}
   & $x$  & \num{ 92.34 +- 0.37 } & \phantom{0}$7.93/9$\phantom{0} & \phantom{0}$0.54$ \\
  & & $y$ & \num{ 92.33 +- 0.33 } &  $10.87/9$\phantom{0} & \phantom{0}$0.29$\\
  & & $z$ & \num{ 92.40 +- 0.38 } &  \phantom{0}$9.39/9$\phantom{0} & \phantom{0}$0.40$  \\
  & & & & & \\[-9pt]
& \multirow{3}{*}{$10^{13.5}\phantom{0}$}
   & $x$ & \num{ 92.45 +- 0.47 } & $18.38/15$ & \phantom{0}$0.24$ \\
  & & $y$ & \num{ 92.47 +- 0.45 } & $20.40/15$ & \phantom{0}$0.16$\\
  & & $z$ & \num{ 92.24 +- 0.43 } & $10.45/15$ & \phantom{0}$0.79$ \\
\hline
 & & & & & \\[-9pt]
\multirow{12}{*}{$1.2$}
& \multirow{3}{*}{$10^{11.07}$}
   & $x$  &  \num{ 92.60 +- 0.22 } & $17.01/8$\phantom{0} & \phantom{0}$0.03$ \\
  & & $y$ &  \num{ 92.41 +- 0.23 } & \phantom{0}$8.85/8$\phantom{0} & \phantom{0}$0.36$\\
  & & $z$ &  \num{ 92.25 +- 0.23 } & $10.29/8$\phantom{0} & \phantom{0}$0.25$  \\ 
  & & & & & \\[-9pt]
& \multirow{3}{*}{$10^{12}\phantom{00}$}
  & $x$  & \num{ 92.53 +- 0.21 }  & \phantom{0}$9.00/8$\phantom{0} & \phantom{0}$0.34$\\
 & & $y$ & \num{ 92.41 +- 0.21 } & \phantom{0}$7.29/8$\phantom{0} & \phantom{0}$0.51$\\
 & & $z$ & \num{ 92.31 +- 0.20 } & \phantom{0}$4.84/8$\phantom{0} & \phantom{0}$0.78$  \\
  & & & & & \\[-9pt]
& \multirow{3}{*}{$10^{13}\phantom{00}$}
   & $x$  & \num{ 92.45 +- 0.33 } & \phantom{0}$3.51/9$\phantom{0} & \phantom{0}$0.94$ \\
  & & $y$ & \num{ 92.53 +- 0.33 } &  $10.13/9$\phantom{0} & \phantom{0}$0.34$\\
  & & $z$ & \num{ 92.31 +- 0.43 } & $12.04/9$\phantom{0} & \phantom{0}$0.21$   \\
  & & & & & \\[-9pt]
& \multirow{3}{*}{$10^{13.5}\phantom{0}$}
   & $x$  & \num{ 92.53 +- 0.51 } & $10.45/15$ & \phantom{0}$0.79$ \\
  & & $y$ & \num{ 92.51 +- 0.53 } & $14.34/15$ & \phantom{0}$0.50$\\
  & & $z$ & \num{ 92.27 +- 0.50 } & $11.86/15$ & \phantom{0}$0.69$ \\
\hline
 & & & & & \\[-9pt]
\multirow{12}{*}{$1.5$}
& \multirow{3}{*}{$10^{11.07}$}
   & $x$  & \num{ 92.60 +- 0.19 } & $28.60/8$\phantom{0} & \num{<0.01} \\
  & & $y$ & \num{ 92.54 +- 0.19 } &  \phantom{0}$8.47/8$\phantom{0} & \phantom{0}$0.39$\\
  & & $z$ & \num{ 92.47 +- 0.19 } & \phantom{0}$6.41/8$\phantom{0} & \phantom{0}$0.60$ \\ 
  & & & & & \\[-9pt]
& \multirow{3}{*}{$10^{12}\phantom{00}$}
  & $x$  & \num{ 92.58 +- 0.20 } & $10.24/8$\phantom{0} & \phantom{0}$0.25$\\
 & & $y$ & \num{ 92.57 +- 0.18 } &  $12.99/8$\phantom{0} & \phantom{0}$0.11$\\
 & & $z$ & \num{ 92.46 +- 0.18 } & \phantom{0}$3.11/8$\phantom{0} & \phantom{0}$0.93$ \\
  & & & & & \\[-9pt]
& \multirow{3}{*}{$10^{13}\phantom{00}$}
   & $x$  & \num{ 92.40 +- 0.46 } & \phantom{0}$6.20/9$\phantom{0} & \phantom{0}$0.72$ \\
  & & $y$ & \num{ 92.76 +- 0.40 } &  $15.19/9$\phantom{0} & \phantom{0}$0.09$\\
  & & $z$ & \num{ 92.57 +- 0.47 } & $14.12/9$\phantom{0} & \phantom{0}$0.12$   \\
  & & & & & \\[-9pt]
& \multirow{3}{*}{$10^{13.5}\phantom{0}$}
   & $x$  & \num{ 91.88 +- 0.98 } & $20.83/15$ & \phantom{0}$0.14$ \\
  & & $y$ & \num{ 92.20 +- 0.82 } & $12.72/15$ & \phantom{0}$0.62$\\
  & & $z$ & \num{ 91.88 +- 0.70 } & \phantom{0}$9.94/15$ & \phantom{0}$0.82$ \\
\hline
 & & & & & \\[-9pt]
\multirow{12}{*}{$1.8$}
& \multirow{3}{*}{$10^{11.07}$}
   & $x$  &  \num{ 92.59 +- 0.17 } & \phantom{0}$6.65/8$\phantom{0} & \phantom{0}$0.58$ \\
  & & $y$ &  \num{ 92.60 +- 0.17 } &  $19.19/8$\phantom{0} & \phantom{0}$0.01$\\
  & & $z$ &  \num{ 92.53 +- 0.18 } &  \phantom{0}$7.66/8$\phantom{0} & \phantom{0}$0.47$\\ \noalign{\vskip 1pt}
  & & & & & \\[-9pt] 
& \multirow{3}{*}{$10^{12}\phantom{00}$}
  & $x$  & \num{ 92.54 +- 0.19 } & \phantom{0}$9.86/8$\phantom{0} & \phantom{0}$0.28$\\
 & & $y$ & \num{ 92.54 +- 0.18 } & \phantom{0}$7.03/8$\phantom{0} & \phantom{0}$0.53$\\
 & & $z$ & \num{ 92.56 +- 0.17 } &  \phantom{0}$3.21/8$\phantom{0} & \phantom{0}$0.92$ \\ \noalign{\vskip 1pt}
  & & & & & \\[-9pt]
& \multirow{3}{*}{$10^{13}\phantom{00}$}
   & $x$  & \num{ 92.90 +- 0.47 } & $11.02/9$\phantom{0} & \phantom{0}$0.28$ \\
  & & $y$ & \num{ 92.81 +- 0.40 } & $16.01/9$\phantom{0} & \phantom{0}$0.07$ \\
  & & $z$ & \num{ 92.32 +- 0.38 } & \phantom{0}$4.92/9$\phantom{0} & \phantom{0}$0.84$   \\ \noalign{\vskip 1pt}
  & & & & & \\[-9pt]
& \multirow{3}{*}{$10^{13.5}\phantom{0}$}
   & $x$  & \num{ 91.79 +- 1.47 } & $13.95/15$ & \phantom{0}$0.53$ \\
  & & $y$ & \num{ 90.92 +- 1.44 } & \phantom{0}$7.40/15$ & \phantom{0}$0.95$\\
  & & $z$ & \num{ 91.68 +- 2.07 } & \phantom{0}$9.77/15$ & \phantom{0}$0.83$ \\
\hline
\end{tabular}
\end{table}

\begin{table}[tbp!]
\caption{Sames as \cref{table:lphr} but for the galaxy samples in redshift space for each redshift (first column), HOD model (second column), and coordinate taken as RSD LoS direction (third column).}
\smallskip
\label{table:lpgz}
\smallskip
\begin{tabular}{cccccc}
\hline\hline
  & & & &&\\[-9pt]
\multirow{2}{*}{$z$} & \multirow{2}{*}{HOD}  &\multirow{2}{*}{LoS}& $\slp$ & \multirow{2}{*}{$\chi^2/N_{\rm dof}$} & \multirow{2}{*}{$p$}\\
 & & & $[h^{-1} \, {\rm Mpc}]$ & & \\
  & & & &&\\[-9pt]
\hline 
 & & & & &\\[-9pt]
\multirow{6}{*}{$0.9$}
& \multirow{3}{*}{1}
    & $x$ &  \num{ 92.34 +- 0.27 } & $13.95/10$ & \phantom{0}$0.18$ \\
  & & $y$ &  \num{ 92.16 +- 0.26 } & $11.37/10$ & \phantom{0}$0.33$ \\
  & & $z$ &  \num{ 92.05 +- 0.26 } & $11.49/10$ & \phantom{0}$0.32$ \\ 
  & & & & &\\[-9pt]
& \multirow{3}{*}{3}
   & $x$ &  \num{ 92.59 +- 0.27 } & \phantom{0}$9.67/10$ & \phantom{0}$0.47$\\
 & & $y$ &  \num{ 92.25 +- 0.29 } & $11.75/10$ & \phantom{0}$0.30$ \\
 & & $z$ &  \num{ 91.93 +- 0.27 } & $19.74/10$ & \phantom{0}$0.03$ \\
\hline
 & & & & &\\[-9pt]
\multirow{6}{*}{$1.2$}
& \multirow{3}{*}{1}
    & $x$ & \num{ 92.24 +- 0.23 } & $10.01/10$ & \phantom{0}$0.44$ \\
  & & $y$ & \num{ 92.13 +- 0.24 }  & $13.32/10$ & \phantom{0}$0.21$\\
  & & $z$ & \num{ 92.25 +- 0.25 }  & $25.28/10$ & \num{<0.01} \\ 
  
  & & & & &\\[-9pt]
& \multirow{3}{*}{3}
   & $x$ & \num{ 92.39 +- 0.26 } & $14.75/10$ & \phantom{0}$0.14$\\
 & & $y$ & \num{ 92.31 +- 0.26 } & \phantom{0}$5.20/10$ & \phantom{0}$0.88$\\
 & & $z$ & \num{ 92.28 +- 0.25 } & \phantom{0}$5.34/10$ & \phantom{0}$0.87$ \\
\hline
 & & & & &\\[-9pt]
\multirow{6}{*}{$1.5$}
& \multirow{3}{*}{1}
    & $x$ & \num{ 92.57 +- 0.21 } & $14.45/10$ & \phantom{0}$0.15$ \\
  & & $y$ & \num{ 92.49 +- 0.20 }  & $16.41/10$ & \phantom{0}$0.09$ \\
  & & $z$ & \num{ 92.52 +- 0.21 }  & \phantom{0}$9.71/10$ & \phantom{0}$0.47$  \\ 
  
  & & & & &\\[-9pt]
& \multirow{3}{*}{3}
   & $x$ & \num{ 92.21 +- 0.27 } & \phantom{0}$6.95/10$ & \phantom{0}$0.73$\\
 & & $y$ & \num{ 92.33 +- 0.30 } & $14.21/10$ & \phantom{0}$0.16$ \\
 & & $z$ & \num{ 92.22 +- 0.26 } & $12.95/10$ & \phantom{0}$0.23$  \\
\hline
 & & & & &\\[-9pt]
\multirow{6}{*}{$1.8$}
& \multirow{3}{*}{1}
    & $x$ & \num{ 92.44 +- 0.24 } & $15.51/10$ & \phantom{0}$0.11$  \\
  & & $y$ & \num{ 92.42 +- 0.23 }  & $11.88/10$ & \phantom{0}$0.29$ \\
  & & $z$ & \num{ 92.40 +- 0.22 }  &  $14.27/10$ & \phantom{0}$0.16$ \\ 
  & & & & &\\[-9pt]
& \multirow{3}{*}{3}
   & $x$ & \num{ 92.75 +- 0.28 } & \phantom{0}$9.06/10$ & \phantom{0}$0.53$ \\
 & & $y$ & \num{ 92.43 +- 0.28 } & \phantom{0}$7.07/10$ & \phantom{0}$0.72$ \\
 & & $z$ & \num{ 92.53 +- 0.29 } &  $13.99/10$ & \phantom{0}$0.17$ \\
\hline
\end{tabular}
\end{table}

\end{appendix}

\end{document}